\documentclass[11pt,onecolumn,logo]{nvidiatechreport}
\usepackage{array,multirow}
\usepackage{tikz}
\usetikzlibrary{arrows.meta,positioning,decorations.pathreplacing}
\usepackage{algorithm,algpseudocode}
\usepackage{cite}
\usepackage{placeins}
\usepackage{bookmark}
\usepackage{etoolbox}
\definecolor{paperlink}{HTML}{145A78}
\newcommand{\paperkeywords}{top-K selection, sparse attention, GPU algorithms, LLM inference, roofline, performance portability}
\renewcommand{\keywordsfont}{\itshape\fontsize{9.5}{12}\selectfont}
\patchcmd{\abscontent}{\vskip1em}{\unskip\par\smallskip}{}{}
\hypersetup{
  pdftitle={Generalizing Guess--Verify--Refine: Self-Sampling for Exact Top-K in Long-Context Sparse Attention Across GPU Generations},
  pdfauthor={Long Cheng, Ritchie Zhao, Yue Weng, Min Li, Timmy Liu, Xianjie Qiao, Kefeng Duan, Meng Wang, Yu-Jung Chen, Xiaoming Chen, Bita Darvish Rouhani, June Yang},
  pdfsubject={Exact top-K selection for long-context sparse attention},
  pdfkeywords={\paperkeywords},
  colorlinks=true,linkcolor=paperlink,citecolor=paperlink,urlcolor=paperlink,
  bookmarksnumbered=true,bookmarksopen=false,pdfdisplaydoctitle=true
}
\renewcommand{\today}{2026-12-18}
\title{Generalizing Guess--Verify--Refine:\\
  Self-Sampling for Exact Top-K in Long-Context\\
  Sparse Attention Across GPU Generations}
\author{Long~Cheng\textsuperscript{*}, Ritchie~Zhao, Yue~Weng, Min~Li, Timmy~Liu, Xianjie~Qiao, Kefeng~Duan,\protect\newline
  Meng~Wang, Yu-Jung~Chen, Xiaoming~Chen, Bita~Darvish~Rouhani, June~Yang\textsuperscript{*}}
\affil{NVIDIA}

\renewcommand{\Affilfont}{\normalfont\fontsize{10}{14}\selectfont}
\correspondingauthor{\textsuperscript{*}\,Correspondence\quad
  Long Cheng (\href{mailto:loncheng@nvidia.com}{loncheng@nvidia.com})\quad
  June Yang (\href{mailto:juney@nvidia.com}{juney@nvidia.com})\\[2pt]
  This work has been submitted to the IEEE for possible publication.\\
  Copyright may be transferred without notice, after which this version may no longer be accessible.}
\setlist[itemize]{leftmargin=1.4em,itemsep=4pt,topsep=2pt,parsep=0pt}
\newtheorem{proposition}{Proposition}
\newcommand{\gvr}{self-sampling GVR}
\newcommand{\Gvr}{Self-sampling GVR}
\newcommand{\us}{\,$\mu$s}

\newcommand{\measuredOperatorRows}{%
TensorRT-LLM radix & 9,746 & 5.57 & 2.10 & 1.52 & 100.00\%\\
DeepSelect & 9,746 & 3.10 & 1.59 & 0.85 & 99.74\%\\
FlashInfer & 9,746 & 2.22 & 1.64 & 1.23 & 100.00\%\\
SGLang, plan + transform$^\dagger$ & 9,746 & 2.00 & 1.49 & 0.95 & 99.94\%\\
SGLang, transform only$^\dagger$ & 9,746 & 1.56 & 1.23 & 0.92 & 99.83\%\\
HPC-Ops & 6,776 & 1.80 & 1.31 & 0.73 & 99.94\%\\
Temporal GVR & 9,746 & 1.62 & 1.18 & 0.69 & 99.68\%\\
\midrule
Fastest stateless other, per case & 9,746 & 1.49 & 1.20 & 0.73 & 99.56\%\\
}

\newcommand{\measuredOpModelRows}{%
TensorRT-LLM radix & 4.97 & 5.25 & 6.08 & 5.91 & 6.68\\
DeepSelect & 2.34 & 2.56 & 3.97 & 3.93 & 3.04\\
FlashInfer & 2.16 & 2.31 & 2.20 & 2.05 & 2.73\\
SGLang, plan + transform$^\dagger$ & 1.97 & 2.05 & 1.98 & 2.32 & 1.74\\
HPC-Ops & 2.48 & --- & 1.56 & 1.97 & 1.66\\
Temporal GVR & 1.60 & 1.70 & 1.58 & 1.54 & 1.86\\
}

\newcommand{\measuredHardwareRows}{%
H100 SXM & 132 & 1980 & 3.13 & 11.12 & 0.89 & 4.98\\
H200 & 132 & 1980 & 4.56 & 9.62 & 1.03 & 5.42\\
H20-3e & 78 & 1980 & 4.43 & 10.73 & 0.92 & 6.10\\
B200 & 148 & 1965 & 7.17 & 9.90 & 1.00 & 5.46\\
R100 & 212 & 2424 & 16.89 & 7.35 & 1.35 & 5.56\\
}

\newcommand{\measuredPortRows}{%
H100 SXM & 0.89 & 0.91 & 0.91 & 1.02 & 0.91 & 0.86 & 0.70 & 4.66\\
H200 & 1.03 & 1.03 & 1.03 & 1.13 & 1.05 & 0.98 & 0.89 & 5.12\\
H20-3e & 0.92 & 0.92 & 0.92 & 1.12 & 1.01 & 0.78 & 0.73 & 5.81\\
B200 & 1.00 & 1.00 & 1.00 & 1.00 & 1.00 & 1.00 & 1.00 & 5.18\\
R100 & 1.35 & 1.30 & 1.29 & 1.25 & 1.26 & 1.36 & 1.66 & ---\\
}

\newcommand{\measuredDeviceRows}{%
H100 SXM & 9.0 & 1 & 132 & 1980 & 2619 & 79.2 & 5120 & 50 & 700 & 3.352 & 3.133 & 2.887 & 3.264\\
H200 & 9.0 & 1 & 132 & 1980 & 3201 & 139.8 & 6016 & 60 & 700 & 4.814 & 4.557 & 4.022 & 4.460\\
H20-3e & 9.0 & 1 & 78 & 1980 & 3201 & 139.8 & 6016 & 60 & 500 & 4.814 & 4.428 & 4.005 & 3.699\\
B200 & 10.0 & 2 & 148 & 1965 & 3996 & 178.4 & 7680 & 126.5 & 1000 & 7.672 & 7.174 & 6.488 & 6.383\\
R100 & 10.7 & 2 & 212 & 2424 & 4752 & 278.5 & 16128 & 126 & 2300 & 19.160 & 16.887 & 12.654 & 12.434\\
}

\newcommand{\measuredModelOne}{%
H100 SXM & 1.034 & \multicolumn{2}{c}{0.993} & \multicolumn{2}{c}{6.02} & \multicolumn{2}{c}{8.92}\\
H200 & 1.108 & \multicolumn{2}{c}{1.001} & \multicolumn{2}{c}{9.60} & \multicolumn{2}{c}{12.97}\\
H20-3e & 1.119 & \multicolumn{2}{c}{1.001} & \multicolumn{2}{c}{10.57} & \multicolumn{2}{c}{13.83}\\
R100 & 1.162 & \multicolumn{2}{c}{1.240} & \multicolumn{2}{c}{6.73} & \multicolumn{2}{c}{10.10}\\
}

\newcommand{\measuredModelLarge}{%
H100 SXM & 0.664 & 0.583 & 0.605 & 12.02 & 9.23 & 23.40 & 19.90\\
H200 & 0.862 & 0.741 & 0.775 & 13.74 & 10.34 & 21.67 & 17.60\\
H20-3e & 0.667 & 0.572 & 0.761 & 14.01 & 15.38 & 17.06 & 33.77\\
R100 & 1.695 & 2.030 & 1.642 & 21.14 & 4.90 & 34.03 & 7.75\\
}

\newcommand{\measuredModeRows}{%
GM time, FP32 / BF16 / FP16 & 9.90 / 6.72 / 6.55\us\\
Speed over FP32, BF16 / FP16 & 1.47$\times$ / 1.51$\times$\\
DeepSelect / self-sampling GVR, BF16 & 2.34$\times$ (GM)\\
\quad GVR win rate / minimum ratio & 99.93\% / 0.91$\times$\\
Deterministic overhead, Flash / Pro / V3.2 & 10.7\% / 16.1\% / 16.9\%\\
}

\newcommand{\measuredLossBreakdownRows}{%
Nonsplit streaming, first pass & 2,342 & 22 & 22 & 0 & 0\\
Nonsplit streaming, retry & 30 & 20 & 1 & 16 & 3\\
Other configurations & 7,374 & 1 & 0 & 0 & 1\\
\midrule
Total & 9,746 & 43 & 23 & 16 & 4\\
}

\newcommand{\measuredRooflineRows}{%
Self-sampling GVR & 40.6 (75.1) & 38.4 (65.8) & 42.2 (63.7)\\
SGLang, plan + transform$^\dagger$ & 23.5 (39.6) & 23.5 (39.5) & 25.5 (36.2)\\
SGLang, transform only$^\dagger$ & 24.6 (39.9) & 24.6 (39.8) & 26.6 (36.5)\\
DeepSelect & 19.6 (58.7) & 18.0 (53.4) & 13.4 (32.4)\\
HPC-Ops & 21.2 (38.1) & --- & 29.3 (50.1)\\
FlashInfer & 16.8 (30.6) & 15.2 (30.5) & 14.1 (19.3)\\
TensorRT-LLM radix & 7.3 (16.0) & 7.4 (15.5) & 7.9 (16.9)\\
\midrule
Temporal GVR & 24.9 (60.8) & 24.4 (57.0) & 27.1 (50.0)\\
}

\newcommand{\diagram}[2]{\begingroup
  \renewcommand{\scriptsize}{\fontfamily{ptm}\fontsize{7}{8.4}\selectfont}%
  \renewcommand{\footnotesize}{\fontfamily{ptm}\fontsize{8}{9.5}\selectfont}%
  \resizebox{#1\linewidth}{!}{#2}%
  \endgroup}
\begin{document}
\begin{abstract}
{\large\bfseries Abstract}\par\smallskip
In long-context sparse attention, radix selection scans each score row repeatedly. Temporal Guess--Verify--Refine (GVR) accelerates exact top-$K$ selection by exploiting correlations between decoding steps. We present \gvr{}, a stateless generalization for both prefill and decode. On the streaming path, two ranks from a sector-aligned current-row sample guide candidate admission and concentrate 256 histogram bins near rank $K$. One pass counts and stages candidates. After verifying that at least $K$ scores qualify and all are staged, with recovery if either fails, GVR refines the crossing bin exactly. On B200, 2,342 of 2,372 nonsplit streaming cases (98.74\%) succeeded on the first pass; with candidates and bins fixed, the sampled upper anchor cut median crossing-bin occupancy from 94 scores to 11. Across 9,746 FP32 DeepSeek-V3.2/V4 cases, GVR achieved 4.98--6.10$\times$ geometric-mean speedups over same-GPU radix on H100 SXM, H200, \mbox{H20-3e}, B200 and Rubin R100, and 1.49$\times$ over the per-case fastest of radix, SGLang, FlashInfer, DeepSelect and HPC-Ops on B200. At batch 1,024, B200 roofline efficiency averages 38.4--42.2\% across the three models, peaking at 63.7--75.1\%. Cross-GPU predictions separate transfer and residual time, with errors governed by parallelism and dispatch on Hopper and bandwidth calibration on Rubin. In TensorRT-LLM on 4--32 GB300s, GVR improved per-user generation rates over radix across all 81 valid DeepSeek-V4 Pro AgentX configurations (median $+$6.5\%), projecting a 10.6\% gain at 1,000\,output tokens/s/GPU under continuous allocation. On eight B200s, single-request time per output token fell 9.2--18.7\% without speculation and 5.7--14.2\% with three speculative tokens.
\end{abstract}
\maketitle

\section{Introduction}\label{sec:intro}
Sparse attention bounds the cost of long-context inference by letting each query attend to a few thousand cached tokens. In DeepSeek Sparse Attention (DSA), a lightweight indexer scores every cached position and an exact top-$K$ selector picks the $K$ positions, 512 to 2,048 in DeepSeek-V3.2 and V4, that the attention kernel will read~\cite{deepseekv32,deepseekv4}. GLM-5 and the sparse layers of Kimi K3.1 Pro adopt the same design~\cite{glm5,kimik31}. The selector runs for every query row of every sparse layer, in decode and in prefill. Its input grows with the context: a 1M-token DeepSeek-V4 context gives indexer rows of 262,127 scores, and one decode launch can carry 1,024 such rows. Its output does not grow. A row of 131,072 FP32 scores occupies 512\,KiB, while its 1,024 selected INT32 indices occupy 4\,KiB.

Any unread score could belong to the answer, so an exact selector must read the whole row at least once. What it can control is the extra work spent locating the boundary between the $K$ winners and the rest. Radix selection, the basis of most production GPU selectors~\cite{zhangsc23,radik}, finds that boundary one key digit at a time. It must histogram the entire row before it knows which digit bucket holds the $K$-th score, then traverse the row again to collect that bucket. The first digit separates little, because indexer scores are concentrated in a narrow range: across 560 captured DeepSeek rows, the leading 8 bits of the order-preserving FP32 key left a median of 2,662.5 scores in the bucket that contains rank $K$, even after the scores below a common floor were discarded (Section~\ref{sec:mech}). On a B200 GPU, the production radix selector of TensorRT-LLM~\cite{trtllm} takes 50.9\us{} for one 262,127-score DeepSeek-V4 Pro row, although one read of the row at the sustained bandwidth takes 0.15\us. For a batch of 1,024 such rows it takes 1,149\us{} against a single-read bound of 150\us.

The first Guess--Verify--Refine (GVR) selector~\cite{temporalGVR2026} changed the order of this work. GVR guesses a threshold, verifies with exact full-row counts that it admits at least $K$ and at most a buffer's worth of scores, and refines the boundary exactly among the admitted candidates. A wrong guess costs time, never correctness. Its first form predicted the threshold from the previous decode step: the current scores at the previous step's top-$K$ indices estimate the current $K$-th score. Later predictors such as LiteTopK~\cite{litetopk} and DoSA~\cite{dosa} move prediction into the indexer (Section~\ref{sec:related}).

Temporal GVR exploits overlap between consecutive top-$K$ sets. On near-64K decodes, per-layer mean overlap ranges from 5.7\% to 86.7\% (Appendix~\ref{app:overlap}). Prefill and the first decode step have no previous top-$K$ set to draw on.

We present \gvr{}, which applies the same verification and refinement principles to thresholds estimated from the current row. This removes the need for per-request selection history, simplifying CUDA Graph replay and prefill--decode handoff. The idea goes back to Floyd and Rivest's SELECT~\cite{floydrivest}: a random sample brackets the target order statistic, and an exact partition of the full input makes the bracket safe. On a GPU, however, the scarce resources are full-row passes, synchronization and on-chip capacity, not comparisons. \Gvr{} reads the sample in sector-aligned windows inside the selection kernel and sizes it to target a fixed number of samples in the admitted tail. One rank sets a threshold based on the target candidate count. A second focuses 256 histogram bins near rank $K$. A fused pass counts and stages candidates. After verifying coverage and complete staging, the kernel emits higher bins and refines the crossing bin exactly. For nonsplit streaming cases that pass on the first attempt, this bin holds a median of 11 scores (Fig.~\ref{fig:binning}).

The same arithmetic runs in four execution families that keep a row in registers, spread it over a thread-block cluster, or stream it with up to one wave of CTAs per row. A host planner chooses the family from the batch, row length, $K$ and device, and one device code base serves Hopper, Blackwell and Rubin GPUs.

Our contributions are:
\begin{itemize}
\item
We derive the sample size from the ratio of row length to target admissions. One sample rank sets the admission threshold and another guides histogram resolution. Full-row counts, complete staging, exact refinement and recovery preserve correctness. On B200, 30 of 2,372 nonsplit streaming cases (1.26\%) required a retry (Sections~\ref{sec:alg} and~\ref{sec:mech}).
\item
We fuse sampling, counting, staging and refinement in one streaming kernel. Thread blocks sharing a row derive disjoint output offsets from bin counts, avoiding output-slot atomics. A planner compatible with CUDA Graphs selects among four execution families, including register-resident paths that skip sampling (Section~\ref{sec:gpu}).
\item
We estimate minimum transfer time from measured read bandwidth and scale the residual inversely with clock rate or with the product of active SM count and clock rate. On 133 large-batch inputs sharing a Hopper kernel family, clock scaling is more accurate on the 132-SM GPUs and active-SM scaling on the 78-SM GPU. On Rubin, the apparent scaling gap depends on the bandwidth reference. At 1,024 rows per batch, B200 roofline efficiency averages 38.4--42.2\% across three models (Sections~\ref{sec:cost}, \ref{sec:mech} and~\ref{sec:porteval}).
\item
Across 9,746 FP32 cases on B200, \gvr{} achieves a 1.49$\times$ geometric mean speedup over the fastest of radix, SGLang, FlashInfer, DeepSelect and HPC-Ops per case. On GB300, it raises per-user generation rates over radix across 81 valid matched AgentX configurations. Combining measured stages under continuous GPU allocation projects a 10.6\% gain at 1,000\,output tokens/s/GPU. On eight B200s, time per output token falls in all 34 paired comparisons (Section~\ref{sec:eval}).
\end{itemize}

\section{Background and Motivation}\label{sec:bg}
\subsection{Top-K selection in sparse attention}
For each query the DeepSeek Sparse Attention indexer produces a row of scores $x_0,\dots,x_{N-1}$, one per cached position in V3.2 and one per compressed group of four positions in V4~\cite{deepseekv32,deepseekv4}. Attention then reads only the $K$ positions with the largest scores. The selector sees only this row, $K$ and the valid length, so the same operator applies to every model with DSA-style selection. Table~\ref{tab:work} lists five DSA indexers, of which we measure the three DeepSeek ones: DeepSeek introduced the design, and its indexers cover $K$ from 512 to 2,048 and compression ratios one and four. GLM-5 and Kimi K3.1 Pro use $K=2{,}048$ without compression, as V3.2 does, although Kimi's 1M-token context gives longer rows than any we measured. Decode produces one row per request and speculative token, so a launch carries one to over a thousand rows; prefill produces one row per prompt token over a causal window. Rows in one launch have different valid lengths, and CUDA Graph replay fixes the launch configuration while those lengths change at every step.

The selector's contract is the following. For a row of $N\ge K$ finite scores it returns $K$ distinct indices whose values form the multiset of the $K$ largest scores. Output order is free, and ties at the boundary may be broken either way; an optional deterministic mode breaks them by index. For $N<K$ it returns all valid indices and pads with $-1$; $-\infty$ scores rank lowest, so a row with fewer than $K$ finite scores is completed with distinct $-\infty$ indices.

\begin{table}[htbp]
\caption{DSA indexers. V3.2 and V4 are DeepSeek models whose rows we captured at the last decode step of random-token prompts; GLM-5 and Kimi K3.1 Pro share the design and are not measured. Heads: indexer heads $\times$ head dimension. Rows: captured layers $\times$ contexts.}\label{tab:work}
\centering\small\setlength{\tabcolsep}{4pt}\renewcommand{\arraystretch}{1.14}
\begin{tabular*}{\linewidth}{@{\extracolsep{\fill}}lrrrrrr@{}}
\toprule
Model & $K$ & Heads & Compr. & Context & Valid scores $N$ & Rows\\
\midrule
V3.2 & 2,048 & 64$\times$128 & 1 & 160K & 4,111--163,775 & 61$\times$7\\
V4 Flash & 512 & 64$\times$128 & 4 & 1M & 1,027--262,127 & 21$\times$9\\
V4 Pro & 1,024 & 64$\times$128 & 4 & 1M & 1,027--262,127 & 30$\times$9\\
\midrule
GLM-5 & 2,048 & 32$\times$128 & 1 & 198K & -- & --\\
Kimi K3.1 Pro & 2,048 & 32$\times$128 & 1 & 1M & -- & --\\
\bottomrule
\end{tabular*}
\end{table}

\subsection{Counting the boundary}\label{sec:count}
\begin{figure}[htbp]
\centering
\diagram{.70}{%
\begin{tikzpicture}[x=1mm,y=1.25mm,font=\scriptsize,
 ax/.style={-{Stealth[length=1.7mm,width=1.15mm]},line width=0.5pt}]
\fill[green!10] (10,0) rectangle (41,16.8);
\node[anchor=north,green!40!black] at (25.5,16.6) {admissible $T$};
\draw[dashed,gray!70] (0,12) -- (67,12) node[right,black]{$B_c$};
\draw[dashed,gray!70] (0,4) -- (67,4) node[right,black]{$K$};
\draw[densely dotted,gray!75] (25,6) -- (41,6);
\draw[ax] (0,0) -- (73,0) node[below left=1pt]{threshold $t$};
\draw[ax] (0,0) -- (0,17.4) node[left=1pt]{$C(t)$};
\draw[thick,blue!60!black] (0.4,14) -- (5,14) -- (5,13) -- (10,13) -- (10,12) -- (15,12) -- (15,11) -- (20,11) -- (20,10) -- (28,10) -- (28,9) -- (31.5,9) -- (31.5,8) -- (35,8) -- (35,7) -- (38,7) -- (38,6) -- (41,6) -- (41,2) -- (50,2) -- (50,1) -- (60,1) -- (60,0) -- (66,0);
\draw[densely dotted] (25,0) -- (25,10); \node[below=1pt] at (25,0) {$T$};
\draw[densely dotted] (41,0) -- (41,2); \node[below=1pt] at (41,0) {$\tau$};
\draw[decorate,decoration={brace,amplitude=1.8pt}] (24.1,0.2) -- (24.1,3.8) node[midway,left=1.5pt]{$K$ winners};
\draw[decorate,decoration={brace,amplitude=1.4pt}] (24.1,4.2) -- (24.1,5.8) node[midway,left=1.5pt]{$E$ ties};
\draw[decorate,decoration={brace,amplitude=1.8pt}] (24.1,6.2) -- (24.1,9.8) node[midway,left=1.5pt]{$D(T)$ shell};
\end{tikzpicture}%
}
\caption{Eq.~\eqref{eq:decomp} on a schematic tail count. $C(t)$ is a non-increasing step function that drops by one at each score and by the tie multiplicity at $\tau$. A threshold $T\le\tau$ admits the $K$ winners, the $E$ surplus ties at $\tau$ and the shell $D(T)$ of scores in $[T,\tau)$. Thresholds in the shaded range satisfy $K\le C(T)\le B_c$; a lower $T$ makes a retry less likely but enlarges $D(T)$.}\label{fig:count}
\end{figure}
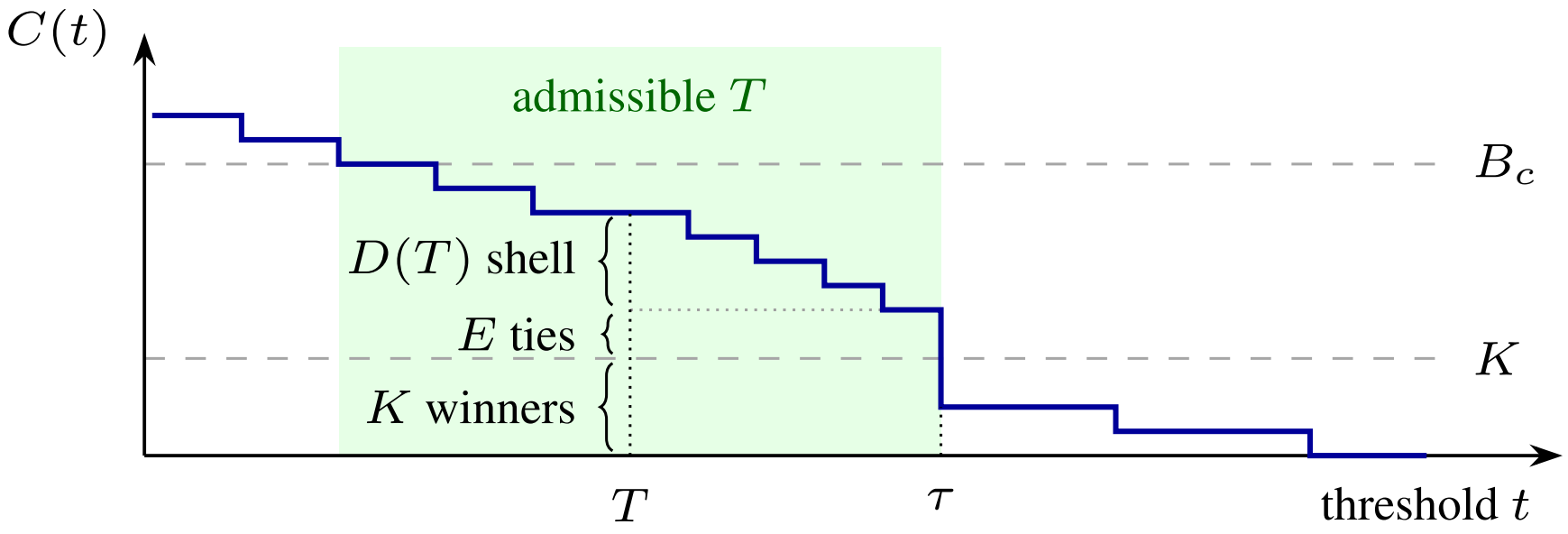

Let $\tau$ be the $K$-th largest score of a row and let
\begin{equation}
C(t)=\left|\{\,i: x_i\ge t\,\}\right|
\end{equation}
count the scores at or above $t$. $C$ is non-increasing, and $C(t)\ge K$ exactly when $t\le\tau$. We call a threshold $T$ \emph{admissible} for a candidate buffer of $B_c$ entries if $K\le C(T)\le B_c$: the admitted set then contains a top-$K$ answer and fits on chip. Its size decomposes as
\begin{equation}
C(T)=K+E+D(T),\qquad D(T)=\left|\{\,i: T\le x_i<\tau\,\}\right|,
\label{eq:decomp}\end{equation}
where $E=C(\tau)-K$ counts surplus ties at the boundary (Fig.~\ref{fig:count}). Any exact selector pays for two things: the full-row passes needed to reach an admissible threshold, and the work spent on the $C(T)$ admitted candidates. A loose threshold saves a pass but inflates $D(T)$, and dense scores near $\tau$ make $D$ grow quickly with the threshold error.

Radix selection obtains its threshold from the digits of an order-preserving integer key. The first pass histograms the leading digit of all $N$ keys, the bucket containing rank $K$ is known only when that pass ends, and a second traversal must collect or re-histogram the bucket. Production implementations reduce the number of passes by fusing iterations, switching to a direct ranking when few candidates remain, and splitting long rows across CTAs~\cite{zhangsc23}, but the second traversal remains.

\subsection{Guess--verify--refine and the source of the guess}
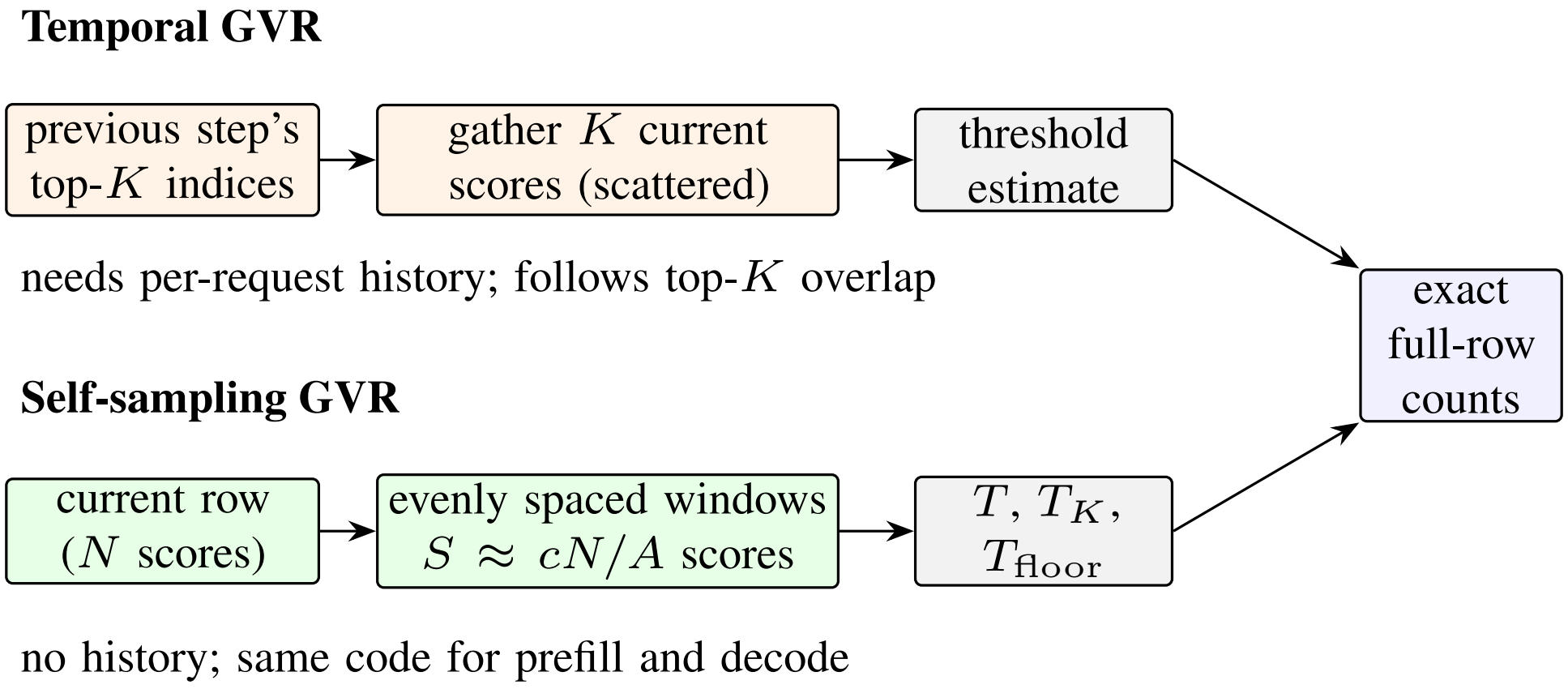
\begin{figure}[htbp]
\centering
\diagram{.77}{%
\begin{tikzpicture}[x=1mm,y=1mm,font=\scriptsize,box/.style={draw,rounded corners=1pt,align=center,inner sep=1.2pt},arr/.style={-{Stealth[length=1.5mm]}}]
\node[anchor=west,font=\scriptsize\bfseries] at (0,25) {Temporal GVR};
\node[box,fill=orange!10,text width=16mm] (h) at (9,18) {previous step's\\ top-$K$ indices};
\node[box,fill=orange!10,text width=24mm] (g) at (33,18) {gather $K$ current\\ scores (scattered)};
\node[box,fill=gray!10,text width=13mm] (t1) at (56.5,18) {threshold\\ estimate};
\draw[arr] (h)--(g); \draw[arr] (g)--(t1);
\node[anchor=west,text width=62mm] at (0,11.5) {needs per-request history; follows top-$K$ overlap};
\node[anchor=west,font=\scriptsize\bfseries] at (0,5) {Self-sampling GVR};
\node[box,fill=green!10,text width=16mm] (r) at (9,-2) {current row\\ ($N$ scores)};
\node[box,fill=green!10,text width=24mm] (w) at (33,-2) {evenly spaced windows\\ $S\approx cN/A$ scores};
\node[box,fill=gray!10,text width=13mm] (t2) at (56.5,-2) {$T$, $T_K$,\\ $T_{\mathrm{floor}}$};
\draw[arr] (r)--(w); \draw[arr] (w)--(t2);
\node[anchor=west,text width=62mm] at (0,-9) {no history; same code for prefill and decode};
\node[box,fill=blue!6,text width=10mm] (v) at (79,8) {exact\\ full-row\\ counts};
\draw[arr] (t1.east)--(v.north west); \draw[arr] (t2.east)--(v.south west);
\end{tikzpicture}%
}
\caption{Source of the guess. Temporal GVR gathers the current scores at the previous step's top-$K$ indices; \gvr{} reads evenly spaced windows of the current row. Both certify the threshold with exact full-row counts.}\label{fig:source}
\end{figure}

Temporal Guess--Verify--Refine (GVR)~\cite{temporalGVR2026} exploits correlations between consecutive decoding steps to predict an admission threshold. It uses current scores at the previous step's top-$K$ indices, verifies admissibility with exact counts, and resolves the boundary among the admitted scores. Because verification is exact, a poor prediction costs only another pass. GVR thus made the selector data-aware without making it approximate, and the later selectors discussed in Section~\ref{sec:related} keep this structure. Fig.~\ref{fig:source} contrasts its temporal source with the current-row sample of \gvr{}.

 On near-64K-token SWE-bench decodes, consecutive top-$K$ overlap averages 71.5\% per layer for V4 Pro but only 47.4\% for V3.2, whose weakest layer averages 5.7\% (Appendix~\ref{app:overlap}). Gathering current scores at $K$ scattered indices underutilizes memory sectors and adds a dependent phase. Sampling aligned windows of the current row improves sector utilization and also works during prefill and the first decode step.

\section{The Self-Sampling GVR Algorithm}\label{sec:alg}
\begin{figure}[htbp]
\centering
\diagram{1}{%
\begin{tikzpicture}[x=1mm,y=1mm,font=\scriptsize,inner sep=0.65mm,
 arr/.style={-{Stealth[length=1.35mm]},line width=.48pt},
 head/.style={font=\footnotesize\bfseries,anchor=west},
 box/.style={rounded corners=1.1pt,line width=.4pt},
 lab/.style={align=center}]
\node[head] at (0,44) {1\quad Guess from the current row};
\node[head] at (61,44) {2\quad Count and stage in one pass};
\node[head] at (121,44) {3\quad Check coverage and staging};
\node[lab] at (27,39.6) {Aligned windows of 8 FP32 scores (32 B)};
\filldraw[fill=black!4] (0,34) rectangle (54,37);
\foreach \i in {0,...,7} {\fill[green!40!black] ({1.5+7*\i},34) rectangle ++(2,3);}
\node[lab] at (27,30) {$S\simeq cN/A$ scores in 256 sample bins};
\draw[arr] (52,33.8)--(52,27.1);
\foreach \i/\h in {0/1.0,1/1.8,2/2.9,3/4.3,4/5.6,5/6.7,6/7.4,7/7.6,8/7.1,9/6.2,10/5.0,11/3.9,12/2.9,13/2.1,14/1.5,15/1.0,16/0.7,17/0.5,18/0.35,19/0.25,20/0.18,21/0.12}
 {\fill[green!40!black!55] ({1+\i*2.3},12.7) rectangle ++(1.9,{\h*1.66});}
\draw[arr] (0,12.7) -- (54,12.7);
\foreach \x/\name/\rk in {30.9/T_{\mathrm{floor}}/2r_A,37.8/T/r_A,44.7/T_K/r_K} {
 \draw[dashed,thin] (\x,12.1)--(\x,26);
 \node at (\x,10) {$\name$};
 \node at (\x,5.9) {$\rk$};}
\node[anchor=west] at (0,10) {Threshold};
\node[anchor=west] at (0,5.9) {Descending rank};
\node at (27,1.6) {A flat sample ($u=v$) uses a conservative bracket};
\draw[arr] (54.8,35.5)--(60.1,35.5);
\draw[box,fill=blue!4] (61,30.3) rectangle (114,40.5);
\node[lab] at (87.5,35.4) {For each $x\ge T$, increment $h_{b(x)}$ and\\stage $(x,i)$. Values above $H$ stay\\in the last bin.};
\foreach \i/\h in {0/9.0,1/7.6,2/6.4,3/5.4,4/4.6,5/3.9,6/3.2,7/2.7,8/2.3,9/1.9,10/1.6,11/1.3,12/1.1,13/0.9,14/0.7,15/0.6,16/0.5,17/0.4,18/0.3,19/2.0}
 {\fill[blue!28!gray!52] ({62+\i*2.55},16.2) rectangle ++(2.15,{\h*1.22});}
\filldraw[fill=orange!90,thin] (97.7,16.2) rectangle ++(2.15,1.0);
\draw[arr] (61,16.2)--(114,16.2);
\draw[decorate,decoration={brace,amplitude=2pt}] (100.2,22.4)--(112.6,22.4) node[midway,above=1.3pt] {$a$ winners};
\draw[thin] (98.8,17.3)--(92.3,22.6) node[above left,inner sep=0pt] {$m$ in bin $j^\ast$};
\node at (62,14.2) {$T$}; \node at (112.2,14.2) {$H$};
\node at (86.5,14.2) {$a<K\le a+m$};
\node[anchor=west] at (61,10.1) {256 bins};
\node[anchor=west] at (61,6.2) {Exact max};
\node[anchor=west] at (61,2.1) {Sample};
\foreach \i in {0,...,12}{
 \draw[thin,black!70] ({75+2.8*\i},5.1)--++(0,2.2);
 \draw[thin,black!70] ({75+1.4*\i},1)--++(0,2.2);}
\draw[thin] (75,5.1) rectangle (108.6,7.3);
\draw[thin] (75,1) rectangle (91.8,3.2);
\fill[orange!90!black] (83.4,5.1) rectangle ++(2.8,2.2);
\fill[orange!90!black] (84.8,1) rectangle ++(1.4,2.2);
\draw[densely dashed,thin] (85.4,.45)--(85.4,8.7);
\node at (75,10) {$T$}; \node at (85.4,10) {$\tau$};
\node at (108,10) {$\max x$}; \node[anchor=west] at (92.3,2.1) {$H$};
\draw[arr] (114.4,35.5)--(120.6,35.5);
\draw[thick] (117.6,35.5)--(117.6,6.2);
\draw[arr] (117.6,21.6)--(120.6,21.6);
\draw[arr] (117.6,6.2)--(120.6,6.2);
\foreach \y in {35.5,21.6} {\fill (117.6,\y) circle (.45mm);}
\draw[box,fill=green!6] (121,29.7) rectangle (176,40.8);
\node[lab] at (148.5,35.25) {\textbf{Refine} \quad $\sum_jh_j\ge K$, all candidates staged\\Emit the $a$ higher scores and select\\the largest $K-a$ of the $m$ in bin $j^\ast$.};
\draw[box,fill=orange!8] (121,14) rectangle (176,28);
\node[lab] at (148.5,21) {\textbf{Underfill} \quad $\sum_jh_j<K$\\Retry at $T_{\mathrm{floor}}$, then $-\infty$ if needed.\\Split rows can stage down to $T_{\mathrm{floor}}$\\in the first pass when underfill is likely.};
\draw[box,fill=black!4] (121,0.3) rectangle (176,12.2);
\node[lab] at (148.5,6.25) {\textbf{Overflow} \quad Staging is incomplete.\\Algorithm~\ref{alg:gvr} recovers by exact selection\\over the full row.};
\end{tikzpicture}%
}
\caption{\Gvr{} on the streaming path. The sample ranks $r_A$, $r_K$ and $2r_A$ set $T$, $T_K$ and $T_{\mathrm{floor}}$. The strips illustrate how the upper edge $H$ derived from $T_K$ can narrow the bin containing $\tau$ at a fixed 256 bins. Full-row counts and complete staging certify the guess before refinement. On B200, 2,342 of 2,372 nonsplit streaming configurations passed on the first try (98.74\%). The other 30 needed a lower threshold.}\label{fig:overview}
\end{figure}
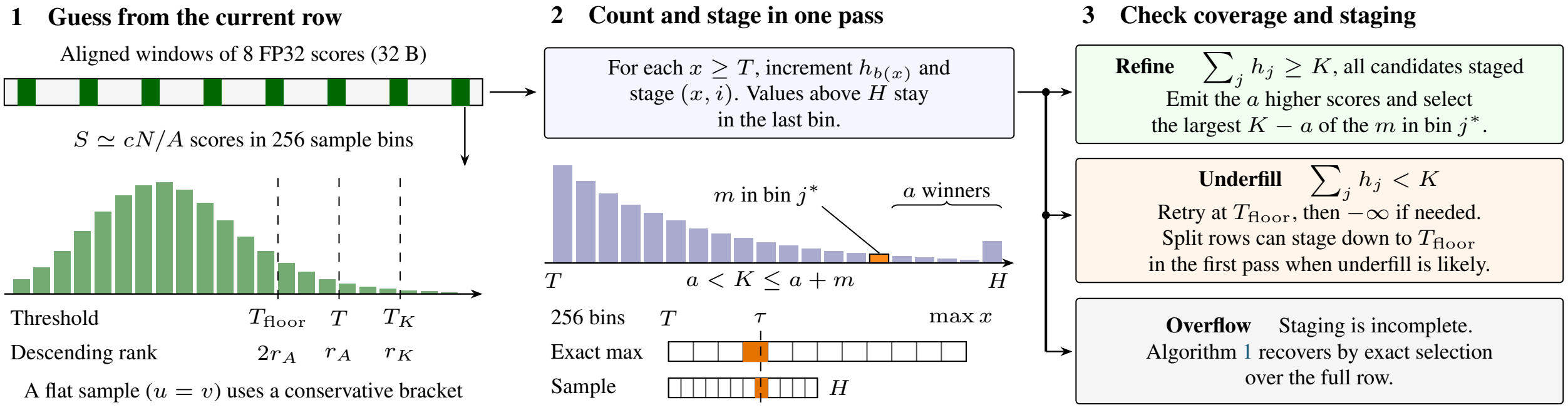

\begin{algorithm}[htbp]
\caption{\Gvr{} streaming selection of one row}\label{alg:gvr}
\small
\begin{algorithmic}[1]
\Require scores $x_{0..N-1}$, $K$; plan $(A,c,B_c)$ from the host planner
\Ensure $K$ indices of an exact top-$K$
\State $S\gets$ windows of 8 adjacent scores, $\approx cN/A$ scores, spaced evenly
\State build 256-bin histogram of $S$ over $[\min S,\max S]$ \Comment{on chip}
\State $T,T_K,T_{\mathrm{floor}}\gets$ bin edges at descending ranks $r_A,r_K,2r_A$
\State $H\gets\max\bigl(T+4\max(T_K-T,0),\,T+8w\bigr)$ \Comment{$w$: sample bin width}
\For{$T'$ \textbf{in} $(T,\,T_{\mathrm{floor}},\,-\infty)$} \Comment{usually one pass}
 \State one pass: for $x_i\ge T'$, $h_{b(x_i)}\mathrel{+}=1$ and stage $(x_i,i)$
 \If{$\sum_j h_j\ge K$ \textbf{and} all admitted scores staged}
 \State $j^\ast\gets$ crossing bin; $a\gets\sum_{j>j^\ast}h_j$; $m\gets h_{j^\ast}$
 \State \Return staged scores in bins $>j^\ast$ $\cup$ exact top-$(K{-}a)$ of bin $j^\ast$
 \ElsIf{staging overflowed} \State \Return exact recovery over the row
 \EndIf
\EndFor
\end{algorithmic}
\end{algorithm}

Fig.~\ref{fig:overview} and Algorithm~\ref{alg:gvr} summarize the streaming form of \gvr{}; the subsections follow its three steps. Register-resident families (Section~\ref{sec:families}) skip the sample but share verification and refinement.

\subsection{Guess: sampling the current row}\label{sec:sample}
\emph{Sample geometry.} A sample window is 8 adjacent FP32 scores, 32 bytes, which fill one memory sector when the window is aligned. Windows are spaced evenly over the valid row: window $j$ covers positions $8jd$ to $8jd+7$ for a stride of $d$ windows. Each work item loads a window with two 16-byte loads; clustered streaming splits 16-score windows between two work items.

\emph{Sample size.} We choose a target population $A\ge K$, the number of scores the first threshold should admit, per launch from $K$, the staging capacity $B_c$ and the batch geometry. For a single row with $K=1{,}024$ that owns 16,384 staging slots (15,360 usable at $K=2{,}048$), for example, $A=4K$; when many rows share the GPU and each gets 4,096 slots (6,144 at $B\ge512$, 7,168 at $B=256$ for $K=2{,}048$), $A=11K/8$. The planner also enforces $A\ge\sqrt{6N}$, which keeps the sample below $c\sqrt{N/6}$ scores, and $A\le B_c/2$. The sample then holds
\begin{equation}
S\approx c\,\frac{N}{A}\quad\text{scores, clamped to }[256,\,N/2],\label{eq:budget}
\end{equation}
rounded to whole windows, with $c\in\{16,32,48,64\}$ chosen per family and $K$. Ranks are computed from the realized $S$:
\begin{equation}
r_A=\left\lfloor\frac{AS}{N}\right\rfloor,\qquad r_K=\left\lfloor\frac{KS}{N}\right\rfloor,\qquad r_{2A}=2r_A.\label{eq:ranks}
\end{equation}
Equation~\eqref{eq:budget} makes $r_A\approx c$: the sample always contains about $c$ scores at or above the admission threshold, whatever the row length. We justify this choice in Section~\ref{sec:risk}.

\emph{Anchors.} The kernel builds a 256-bin histogram of the sample between its minimum $u$ and maximum $v$, with bin width $w=(v-u)/256$. One descending scan of the counters finds the three rank crossings. The admission threshold $T$ is the lower edge of the bin containing rank $r_A$, the upper anchor $T_K$ the edge at rank $r_K$, and the floor $T_{\mathrm{floor}}$ the edge at rank $2r_A$. The verification histogram spans $[T,H]$ with
\begin{equation}
H=\max\!\bigl(T+4\max(T_K-T,0),\;T+8w\bigr),\label{eq:upper}
\end{equation}
capped at the sample maximum. Scores above $H$ fall into the top bin and remain candidates. The factor 4 leaves room for sampling error in $T_K$; the second term keeps the range at least eight sample bins wide.

\emph{Example.} A DeepSeek-V4 Pro layer-40 row at 512K context has $N=131{,}075$ and $K=1{,}024$. For a launch of 512 such rows, $A=1{,}408$ and $c=64$, so the kernel reads 744 windows spaced 176 scores apart, $S=5{,}952$ or 4.5\% of the row, with ranks $r_A=63$, $r_K=46$ and $2r_A=126$.

\subsection{Why the sample scales with N/A}\label{sec:risk}
For the analysis we treat sample positions as random. Let $Y_t$ be the number of sampled scores at or above $t$; then $Y_t$ is hypergeometric with mean $S\,C(t)/N$. The first threshold underfills, $C(T)<K$, only if $T>\tau$, which requires at least $r_A$ sampled scores above $\tau$. Their expected number is $SK/N\approx cK/A$. Staging overflows only if fewer than $r_A$ sampled scores reach the $B_c$-th largest score, whose expected count is $cB_c/A$. Hence
\begin{align}
P_{\mathrm{under}}&\approx\Pr\!\left[Y_\tau\ge c\right], & \mathbb{E}\,Y_\tau&=cK/A,\label{eq:risk}\\
P_{\mathrm{over}}&\approx\Pr\!\left[Y_{(B_c)}< c\right], & \mathbb{E}\,Y_{(B_c)}&=cB_c/A.\nonumber
\end{align}
 For uniform sampling and a small sampling fraction, we approximate the counts by Poisson variables. At fixed $c$, $A/K$ and $B_c/A$, their approximate means are independent of $N$. Scaling $S$ with $N/A$ maintains that property as rows grow. The Poisson approximation gives $P_{\mathrm{under}}\approx10^{-19}$ for a single row ($c=64$, $A=4K$), 0.9\% when rows share the GPU ($A=11K/8$) and 1.8\% for $K=512$ ($c=32$, $A=3K/2$). For $B_c/A\approx2.9$, $P_{\mathrm{over}}<10^{-24}$. With rounded sample sizes and ranks, the hypergeometric underfill estimate reaches 2.48\% at $K=512$ (Appendix~\ref{app:risk}). Larger $c$ or $A/K$ would lower $P_{\mathrm{under}}$ at the cost of more samples or candidates. Section~\ref{sec:mech} reports measured retries for the actual sampling windows.

\subsection{Verify: one pass with many thresholds}\label{sec:verify}
The verification pass reads every valid score once. A score $x\ge T$ is admitted, counted in bin
\begin{equation}
b(x)=\min\!\left(\left\lfloor 256\,\frac{x-T}{H-T}\right\rfloor,\,255\right),
\end{equation}
and staged as a (score, index) pair. The 256 bin counts $h_j$ give the exact value of $C$ at all 256 bin edges, $C(t_j)=\sum_{l\ge j}h_l$, from the same classification work; a scalar verification would need a separate pass per trial threshold. Radix digit histograms also count many thresholds per pass. The difference is where the bins lie: here the sample places them on the narrow value range around the expected $K$-th score, and Section~\ref{sec:mech} shows that this placement matters more than the number of bins. The pass establishes two separate facts. The total $\sum_j h_j\ge K$ certifies that $T\le\tau$, and an untruncated staging count certifies that every admitted score is held on chip. A full buffer alone does not prove completeness, so we count admissions before truncation. No sample can replace this pass: $s$ sampled scores at or above $T$ leave $C(T)$ anywhere in $[s,\,s+N-S]$, far wider than $[K,B_c]$ on long rows.

\subsection{Refine: rank only the crossing bin}\label{sec:refine}
Scanning the bins from the top gives the crossing bin $j^\ast$ with
\begin{equation}
a=\sum_{l>j^\ast}h_l<K\le a+h_{j^\ast},\qquad m=h_{j^\ast}.
\end{equation}
All $a$ scores in higher bins are winners and all scores in lower bins lose, so only $K-a$ of the $m$ crossing-bin scores remain to be chosen. If $m=K-a$ the bin is emitted whole. Otherwise a direct parallel ranking handles $m\le96$ in register families and $m\le288$ in streaming families, and larger bins use an exact radix refinement over the $m$ order-preserving keys. The bins discretize only the search range. Final decisions compare full keys, so ties are resolved exactly.

\begin{proposition}[Exactness]
If every valid score is classified, $\sum_j h_j\ge K$, and every admitted score is staged, then the returned indices are an exact top-$K$ of the row.
\end{proposition}
\begin{proof}
$\sum_jh_j=C(T)\ge K$ implies $T\le\tau$, so every score above $\tau$ and at least $K$ scores at or above $\tau$ are admitted. The bin map is non-decreasing in $x$, so each score in a bin above $j^\ast$ is at least every score in $j^\ast$ and below it. Since $a<K$, every such score is a winner; since $a+m\ge K$, no score below $j^\ast$ is needed. Exact selection of $K-a$ from the staged bin $j^\ast$ completes a set whose value multiset equals that of the $K$ largest scores.
\end{proof}

The sample appears nowhere in this argument. It changes how many passes run, how many candidates are staged and how large $m$ is, but not the output.

\subsection{Recovery}\label{sec:recover}
If $\sum_j h_j<K$, Algorithm~\ref{alg:gvr} retries at $T_{\mathrm{floor}}$ and then at $-\infty$ if necessary. To avoid a costly rescan, split rows at risk of underfill stage down to $T_{\mathrm{floor}}$ in the first pass and use $T$ only when its count suffices. On overflow, exact recovery uses staged values only if they cover all possible winners. Otherwise it reselects over the full row. A flat sample ($u=v$) calls for a conservative bracket. Selection remains exact for all finite scores, including ties. Positive infinities trigger whole-row selection. NaN order is unspecified.

\emph{Example, continued.} On the layer-40 row of Section~\ref{sec:sample}, $T$ admits only 881 scores, so the kernel rescans at $T_{\mathrm{floor}}$ (2,348 admitted, 1,022 above the crossing bin, 2 of its 12 chosen); layer 44 of the same launch needs one pass (2,449 admitted, 1,019 above, 5 of 6 chosen).

\subsection{Cost model and roofline}\label{sec:cost}
For a launch of $B$ rows, the expected time of the streaming path is approximately
\begin{equation}
t\approx t_0+(1+p)\,\frac{Q_{\mathrm{row}}}{\beta}+\frac{4S_{\mathrm{tot}}}{\beta}+t_{\mathrm{stage}}\!\bigl(C(T)\bigr)+t_{\mathrm{ref}}(m)+t_{\mathrm{merge}}(R),\label{eq:cost}
\end{equation}
where $Q_{\mathrm{row}}=4BN$ bytes, $\beta$ is the bandwidth the launch attains, $p$ is the retry probability, $S_{\mathrm{tot}}$ the sampled scores over all rows, and $t_{\mathrm{merge}}$ the cost of combining $R$ CTAs that share a row. The radix selectors we evaluate replace $(1+p)$ by their number of row-scale passes, at least two. Following the roofline model~\cite{roofline}, we count one unit of useful work per input score, $W=BN$, and the minimum traffic of one read and one index write, $Q_{\min}=4B(N+K)$. The arithmetic intensity
\begin{equation}
I=\frac{W}{Q_{\min}}=\frac{N}{4(N+K)}\in\left(\tfrac18,\tfrac14\right)\ \text{comparisons/byte}
\end{equation}
lies far below the ridge of any current GPU. On B200, a measured read bandwidth of 7.17\,TB/s (Appendix~\ref{app:model}) and $3.7\times10^{13}$ comparisons/s place the ridge at 5.16 comparisons/byte. Top-$K$ selection is therefore bandwidth-bound, and its efficiency is the fraction of the bandwidth roof it reaches,
\begin{equation}
\rho=\frac{Q_{\min}}{\beta_{\mathrm{peak}}\,t}.\label{eq:rho}
\end{equation}
A selector that needs $n$ full passes cannot exceed $\rho=1/n$. Conversely, for one 262,127-score row, $Q_{\min}/\beta=0.15$\us{} lies far below $t_0$, so small batches are latency-bound by phases, synchronization and active SMs. \Gvr{} removes passes via sampling and spreads single rows across SMs via its execution families (Section~\ref{sec:gpu}).

\section{Mapping Self-Sampling GVR onto GPUs}\label{sec:gpu}
 Table~\ref{tab:codesign} maps each FP32 cost term of Eq.~\eqref{eq:cost} to its algorithmic choice and the GPU mechanism detailed below.
\begin{table}[htbp]
\caption{FP32 cost terms of Eq.~\eqref{eq:cost}, design choices and GPU mechanisms. Rows link costs to mechanisms rather than reporting runtime shares.}\label{tab:codesign}
\centering\small\setlength{\tabcolsep}{4pt}\renewcommand{\arraystretch}{1.14}
\begin{tabular*}{\linewidth}{@{\extracolsep{\fill}}lll@{}}
\toprule
Cost term & Design choice & GPU mechanism\\
\midrule
$(1{+}p)Q_{\mathrm{row}}/\beta$ & Calibrate the threshold & Fuse counting and staging\\
$4S_{\mathrm{tot}}/\beta$ & Sample $S\approx cN/A$ scores & Load aligned sectors\\
$t_{\mathrm{stage}}$ & Size $A$ to capacity & Reserve slots per warp\\
$t_{\mathrm{ref}}(m)$ & Set $H$ from $T_K$ & Rank small bins directly\\
$t_{\mathrm{merge}}(R)$ & Prefix-sum CTA counts & Write disjoint output slots\\
$t_0$ & Choose a plan by shape & Replay a fixed launch plan\\
\bottomrule
\end{tabular*}
\end{table}

\subsection{Sampling inside the selection kernel}
\begin{figure}[htbp]
\centering
\diagram{.76}{%
\begin{tikzpicture}[x=1mm,y=1mm,font=\scriptsize,inner sep=.38mm,
 arr/.style={-{Stealth[length=1.1mm]},line width=.42pt},
 head/.style={anchor=west,font=\scriptsize\bfseries},
 cell/.style={draw,line width=.38pt,rounded corners=.35mm,align=center,minimum height=6.8mm}]
\node[head] at (0,28) {(a) Sampling one 32-byte sector};
\foreach \x in {0,44} {
 \draw[fill=black!4] (\x,21.5) rectangle ++(39,4);
 \foreach \i in {0,...,7}{
    \ifnum\x=44 \fill[green!40!black!58] ({\x+4.875*\i},21.5) rectangle ++(4.875,4);\fi
    \draw[thin] ({\x+4.875*\i},21.5) rectangle ++(4.875,4);}}
\filldraw[fill=green!40!black!58,thin] (0,21.5) rectangle ++(4.875,4);
\draw[very thick] (63.5,21.2)--(63.5,25.8);
\node at (19.5,19.2) {One FP32 score (4 B)};
\node at (63.5,19.2) {Eight FP32 scores ($2\times16$ B)};
\node[head] at (0,14.8) {(b) Verification, one warp iteration};
\node[cell,minimum width=17mm,fill=blue!4] (mask) at (8.5,8) {$x\ge T$\\lane masks};
\node[cell,minimum width=18mm,fill=blue!4] (offset) at (29.9,8) {Count and\\prefix sum};
\node[cell,minimum width=19.5mm,fill=blue!4] (base) at (52.7,8) {One atomic\\reserves $q$ slots};
\node[cell,minimum width=17mm,fill=green!6] (store) at (74.5,8) {Stage at\\base $+\,d_i$};
\draw[arr] (mask)--(offset); \draw[arr] (offset)--(base); \draw[arr] (base)--(store);
\draw[arr] (mask.south)--++(0,-2.8)--++(4.9,0);
\node[anchor=west] at (14,1.75) {Update shared bin counts in the same pass.};
\end{tikzpicture}%
}
\caption{Sector use and candidate staging. A warp reserves one contiguous interval for its $q$ candidates. The histogram counts each admission separately.}\label{fig:staging}
\end{figure}
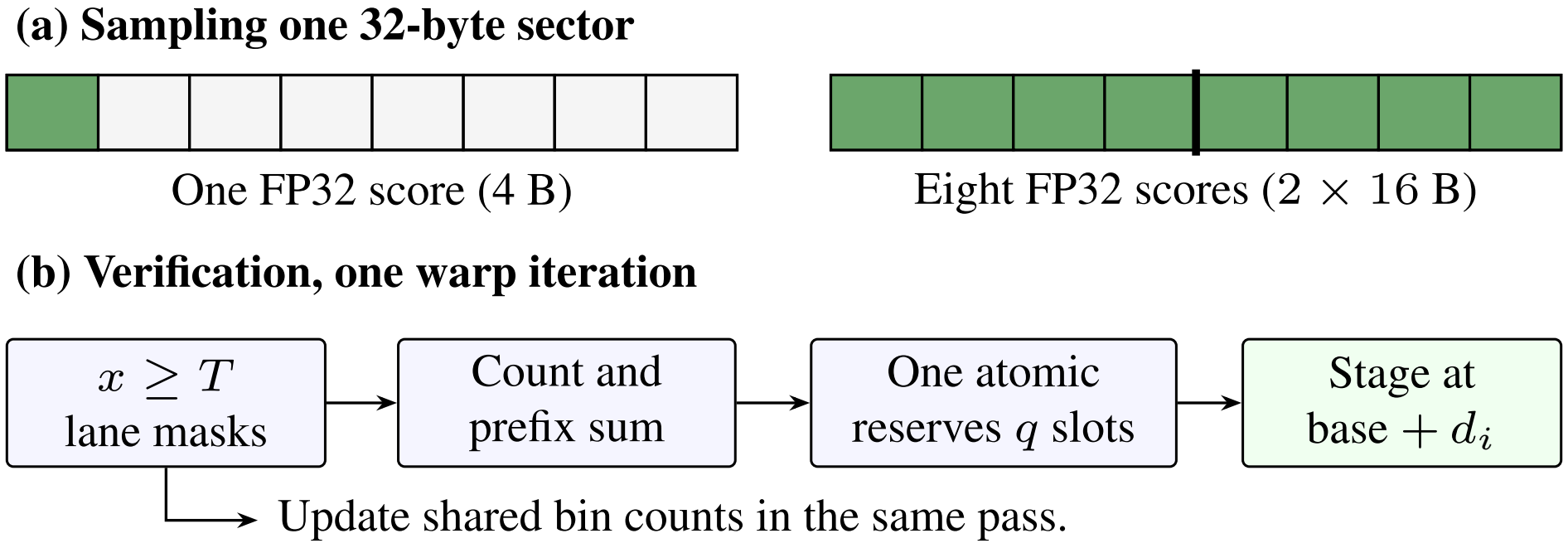

An aligned eight-score FP32 window uses all 32 bytes of a sector (Fig.~\ref{fig:staging}a). The row in Section~\ref{sec:sample} needs 23.8\,KB of samples for 524\,KB of scores. The selection kernel issues two non-coherent 16-byte loads per window. Threads retain the first two vectors in registers and reload extra windows to limit register lifetimes. Warp shuffles and one CTA barrier give the sample extrema. Threads fill 256 counters with shared-memory atomics. Warp~0 scans them for all three ranks and clears them for verification. During variable-length decode, warp~0 computes the sampling geometry while other warps prefetch scores.

\subsection{One fused verification pass}
As threads stream 16-byte vectors, they count admitted scores and reserve space for them (Fig.~\ref{fig:staging}b). A warp reserves $q$ slots with one shared-memory atomic. Lane $i$ starts at the returned base plus its exclusive prefix $d_i$ of mask population counts. Bin updates use separate shared-memory atomics in the same pass. Deferring these updates costs 1.35\% (Section~\ref{sec:mech}). The staging slab holds 4,096--16,384 score--index pairs per row. Under tighter limits we store indices and reread scores.

\subsection{Four execution families}\label{sec:families}
\begin{figure}[htbp]
\centering
\includegraphics[width=.84\linewidth]{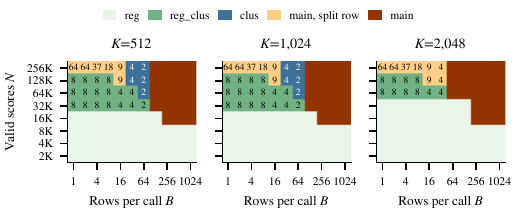}
\caption{B200 plans by batch size $B$ and row length $N$. Numbers count CTAs per row. The two main entries distinguish split rows from rows handled by a single CTA.}\label{fig:dispatch}
\end{figure}

The planner selects one of four execution families from $(B,N_{\mathrm{pad}},K)$, score type, deterministic mode, SM count and architecture (Table~\ref{tab:families} and Fig.~\ref{fig:dispatch}). All use exact verification and refinement.

\begin{table}[htbp]
\caption{Execution families of \gvr{}. Each runs the verification and refinement of Section~\ref{sec:alg}; the streaming families also sample.}\label{tab:families}
\centering\small\setlength{\tabcolsep}{4pt}\renewcommand{\arraystretch}{1.14}
\begin{tabular}{@{}>{\raggedright\arraybackslash}p{0.12\linewidth}>{\raggedright\arraybackslash}p{0.46\linewidth}>{\raggedright\arraybackslash}p{\dimexpr0.42\linewidth-4\tabcolsep}@{}}
\toprule
Family & Where the row lives & Used for\\
\midrule
reg & one CTA's registers; exact 1,024- or 2,048-bin histogram of the resident values & short rows ($N\lesssim16$K) at any batch size\\
reg\_clus & registers of a 2-, 4- or 8-CTA cluster; histograms merged in distributed shared memory & 16K--128K scores when few rows leave SMs idle\\
clus & streamed by a 2--8-CTA cluster; histograms and candidates merged in distributed shared memory & long rows at moderate batch sizes\\
main & streamed by one CTA per row, or split over up to one wave of CTAs (148 on B200) through a global workspace & long rows at batch 1--32 (split) and large batches\\
\bottomrule
\end{tabular}
\end{table}

The register families have the whole row on chip, so they skip sampling: the first $K$ resident values give the initial bracket, and full-row classification and crossing-bin refinement proceed as in Section~\ref{sec:alg}. For small batches, splitting long rows is what keeps the latency-bound regime short. At $B=1$ and $N=262{,}127$, the split main family runs a row on 64 CTAs, each scanning about 4,100 scores.

\subsection{Sharing a row without output atomics}
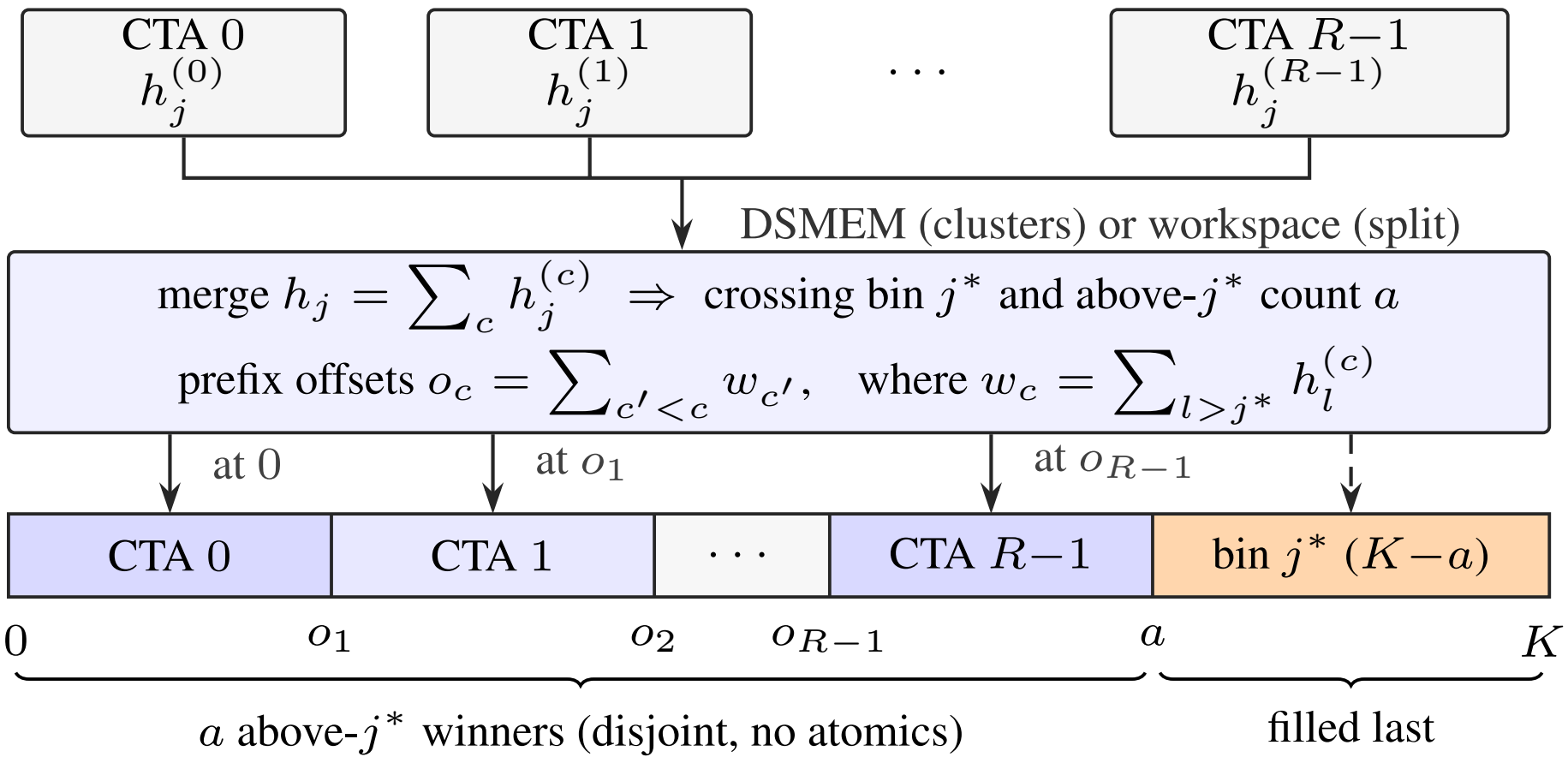
\begin{figure}[htbp]
\centering
\diagram{.76}{%
\begin{tikzpicture}[
  x=1mm, y=1mm, font=\scriptsize,
  box/.style={draw=black!85, rounded corners=1pt, line width=0.5pt, align=center, inner xsep=2pt, inner ysep=1.3pt},
  arr/.style={-{Stealth[length=1.7mm,width=1.15mm]}, line width=0.55pt, draw=black!85}
]

\node[box, fill=gray!8, minimum width=17.5mm, minimum height=6.6mm] (c0) at (9.5, 32.8)
  {CTA $0$\\[0.2pt]$h_j^{(0)}$};
\node[box, fill=gray!8, minimum width=17.5mm, minimum height=6.6mm] (c1) at (31.5, 32.8)
  {CTA $1$\\[0.2pt]$h_j^{(1)}$};
\node at (49.5, 32.8) {$\cdots$};
\node[box, fill=gray!8, minimum width=21.5mm, minimum height=6.6mm] (cR) at (70.5, 32.8)
  {CTA $R{-}1$\\[0.2pt]$h_j^{(R-1)}$};

\node[box, fill=blue!6, minimum width=83.5mm] (mrg) at (41.75, 18.2)
  {merge $h_j = \sum_c h_j^{(c)} \;\Rightarrow\;$ crossing bin $j^\ast$ and above-$j^\ast$ count $a$\\[1pt]
   prefix offsets $o_c = \sum_{c'<c} w_{c'}$,\quad where $w_c = \sum_{l>j^\ast} h_l^{(c)}$};

\coordinate (busY) at (0, 27.1);
\draw[line width=0.55pt, draw=black!85]
  (c0.south) -- (c0.south |- busY) -- (cR.south |- busY) -- (cR.south)
  (c1.south) -- (c1.south |- busY);
\draw[arr] (36.5, 27.1) -- (36.5, 0 |- mrg.north);
\node[anchor=west, text=black!80] at (38.3, 24.4) {DSMEM (clusters) or workspace (split)};

\fill[blue!15]   (0, 4.4) rectangle (17.5, 8.9);
\fill[blue!9]    (17.5, 4.4) rectangle (35.0, 8.9);
\fill[gray!6]    (35.0, 4.4) rectangle (44.5, 8.9);
\fill[blue!15]   (44.5, 4.4) rectangle (62.0, 8.9);
\fill[orange!32] (62.0, 4.4) rectangle (83.5, 8.9);

\draw[line width=0.5pt, draw=black!85] (0, 4.4) rectangle (83.5, 8.9);
\foreach \x in {17.5, 35.0, 44.5, 62.0} {
  \draw[line width=0.5pt, draw=black!85] (\x, 4.4) -- (\x, 8.9);
}

\node at (8.75, 6.65)  {CTA $0$};
\node at (26.25, 6.65) {CTA $1$};
\node at (39.75, 6.65) {$\cdots$};
\node at (53.25, 6.65) {CTA $R{-}1$};
\node at (72.75, 6.65) {bin $j^\ast$ ($K{-}a$)};

\draw[arr]                 (8.75, 0 |- mrg.south)  -- (8.75, 8.9);
\draw[arr]                 (26.25, 0 |- mrg.south) -- (26.25, 8.9);
\draw[arr]                 (53.25, 0 |- mrg.south) -- (53.25, 8.9);
\draw[arr, densely dashed] (72.75, 0 |- mrg.south) -- (72.75, 8.9);

\node[anchor=west, text=black!75] at (9.7, 11.6)  {at $0$};
\node[anchor=west, text=black!75] at (27.2, 11.6) {at $o_1$};
\node[anchor=west, text=black!75] at (54.2, 11.6) {at $o_{R-1}$};

\node[anchor=north] at (0.4, 4.2)  {$0$};
\node[anchor=north] at (17.5, 4.2) {$o_1$};
\node[anchor=north] at (35.0, 4.2) {$o_2$};
\node[anchor=north] at (44.5, 4.2) {$o_{R-1}$};
\node[anchor=north] at (62.0, 4.2) {$a$};
\node[anchor=north] at (83.1, 4.2) {$K$};

\draw[decorate, decoration={brace, mirror, amplitude=2pt}, line width=0.5pt]
  (0.4, 0.3) -- (61.6, 0.3)
  node[midway, below=2pt] {$a$ above-$j^\ast$ winners (disjoint, no atomics)};
\draw[decorate, decoration={brace, mirror, amplitude=2pt}, line width=0.5pt]
  (62.4, 0.3) -- (83.1, 0.3)
  node[midway, below=2pt] {filled last};
\end{tikzpicture}%
}
\caption{Disjoint output slots without output atomics. Each CTA uses merged counts to locate $j^\ast$, then writes its higher-bin winners at offset $o_c$. The remaining $K-a$ slots come from bin $j^\ast$.}\label{fig:rowshare}
\end{figure}
When $R$ CTAs share a row, CTA $c$ builds its own bin counts $h^{(c)}_j$. The merged counts $h_j=\sum_c h_j^{(c)}$ determine $j^\ast$ and $a$ for everyone, and CTA $c$ writes its winners from bins above $j^\ast$ starting at
\begin{equation}
o_c=\sum_{c'<c}\ \sum_{l>j^\ast}h^{(c')}_l.
\end{equation}
These ranges are disjoint and their union is exactly the first $a$ output slots (Fig.~\ref{fig:rowshare}), so no output atomics are needed and the crossing-bin quota $K-a$ is filled last. In the cluster families, CTAs exchange counts through distributed shared memory~\cite{cudapg}, with asynchronous stores where the plan allows, so the merge never leaves the GPC. Split main CTAs publish counts and candidates to a global workspace and increment a per-row arrival word; the last CTA to arrive merges the candidates and resets the word, which keeps the workspace valid for the next CUDA Graph replay.

\subsection{Integration in TensorRT-LLM}
\Gvr{} replaces decode and prefill top-$K$ in the TensorRT-LLM DSA path shared by GLM-5 and DeepSeek-V3.2. Decode derives each valid prefix on device from KV lengths, speculative offset and compression ratio. Prefill passes a causal window $[s,e)$ and returns indices relative to $s$. Both row adapters feed the same streaming core. Sampling the current row removes the need to allocate, seed or update a selection history. CUDA Graph capture freezes the launch plan for a band of row lengths. Each row computes its dynamic parameters on device from its actual length.

\subsection{One code base across Hopper, Blackwell and Rubin}\label{sec:port}
The shared kernels compile unchanged for Hopper (sm\_90a), Blackwell (sm\_100a, sm\_103a) and Rubin (sm\_107a). They serve all FP32 inputs on H20-3e, B200 and R100 and 80.6\% on H100 SXM and H200. The latter GPUs can co-schedule 30 four-CTA or 39 three-CTA clusters, so batches of 31--39 rows use three CTAs per row. For the other 19.4\% of inputs on these 132-SM GPUs, a persistent wrapper overlaps streaming, sampling and selection across rows (Fig.~\ref{fig:controls}a).

\FloatBarrier
\section{Evaluation}\label{sec:eval}
 We evaluate B200 operator speed (Section~\ref{sec:op}), underlying mechanisms (Section~\ref{sec:mech}), cross-GPU portability (Section~\ref{sec:porteval}), and end-to-end inference (Section~\ref{sec:e2e}).

\subsection{Methodology}\label{sec:method}
\begin{figure}[htbp]
\centering
\includegraphics[width=1\linewidth]{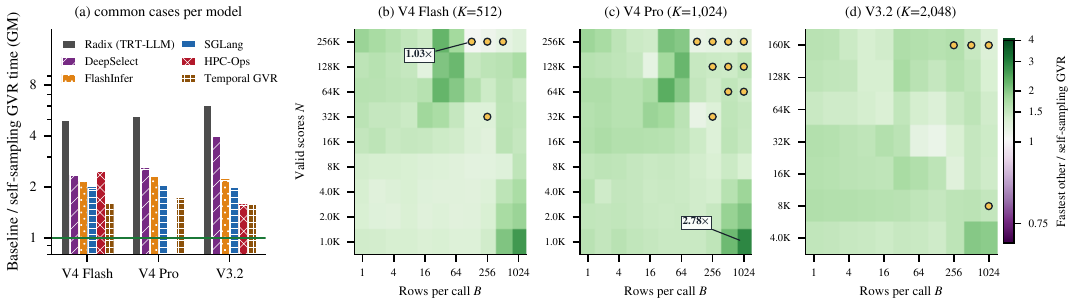}
\caption{B200 operator comparison (FP32, 10-call cold means). (a) Geometric mean of baseline time divided by \gvr{} time on shared cases per model; SGLang includes planning and HPC-Ops omits V4 Pro ($K=1{,}024$). The line at one denotes \gvr{}. (b--d) Layer-averaged geometric mean of the per-case fastest stateless alternative (using SGLang transform-only; Section~\ref{sec:method}) divided by \gvr{} time. Circles mark the 18 cells (all at $B\ge128$) containing at least one single-case loss; labels mark the global extrema (1.03$\times$ and 2.78$\times$).}\label{fig:operator}
\end{figure}
\emph{Workloads.} The main grid uses the 886 captured rows in Table~\ref{tab:work}. We cast each row to the target precision, pad row stride to a multiple of 64 scores (preserving each row's exact valid length $N$), and copy it contiguously to each of 11 batch sizes. This fixes the score distribution as parallel work varies. The serving experiments use heterogeneous requests.

\emph{Selectors.} We compare \gvr{} in TensorRT-LLM (hint-free variable-length entry, FP32 scores, INT32 indices) with six selectors: TensorRT-LLM CUDA radix; temporal GVR~\cite{temporalGVR2026} given true previous-step indices; SGLang top-$K$ v2, with and without planning~\cite{sglang}; FlashInfer 0.6.14 \texttt{top\_k} (FP32 values, INT64 indices)~\cite{flashinfer}; DeepSelect v1.0.0 (FP32, unsorted INT32)~\cite{deepselect}; and HPC-Ops Top-K (\texttt{9d3e7ca}, \texttt{sm\_100a}, FP32, preallocated counters/workspace; $K\in\{512,2{,}048\}$, 6,776 cases)~\cite{hpcops}. The fastest other selector per case is the minimum of radix, SGLang transform-only, FlashInfer, DeepSelect and, where supported, HPC-Ops.

\emph{Timing.} We use a TensorRT-LLM build (software stack in Appendix~\ref{app:repro}). After ten warm-ups, each cold call follows a 512\,MiB eviction write outside its NVTX range. We sum GPU kernel times at default clocks, excluding compilation, input preparation and host work. On B200 all FP32 selectors run in the same process, rotating order on each repetition. We compare ten-cold-call means per case and take the geometric mean of their ratios. DeepSelect receives extra row padding when its 1,024-byte stride alignment requires it. On identical aligned buffers its FP32 ratio matches Table~\ref{tab:op} at 3.10$\times$. The separate cross-GPU study uses medians of 24 cold calls per case on driver 620.70.10.

\emph{Exactness.} For every row we verify index range, uniqueness and score multiset against same-precision \texttt{torch.topk}. All 9,746 B200 cases pass for every supported selector (6,776 for HPC-Ops), as do all 146,190 main-grid GVR cases across five GPUs and three precisions. However, SGLang v2 is only conditionally exact: its FP16 coarse threshold-bin buffer is capped at 2,048 entries (\texttt{kMaxNumTie}) and silently truncates overflow without rescanning, leaving zero headroom at $K=2{,}048$. While all 9,746 grid snapshots pass, long-sequence DeepSeek-V3.2 ($K=2{,}048$) rows exceeding 2,048 threshold-bin entries can return inaccurate results; \gvr{} enforces exactness unconditionally via verified counts and recovery.

\subsection{Operator performance on B200}\label{sec:op}
\begin{table}[htbp]
\caption{ Selector time over \gvr{} time on B200 (FP32, 10-call cold means; median \gvr{} 8.25\us; GM, P5, Min of per-case ratios; Wins: \gvr{} faster). Fastest stateless other excludes temporal GVR; HPC-Ops covers $K\in\{512,2{,}048\}$. $^\dagger$Conditionally exact: 2,048-entry FP16 threshold-bin cap, no overflow rescan (Section~\ref{sec:method}).}\label{tab:op}
\centering\small\setlength{\tabcolsep}{4pt}\renewcommand{\arraystretch}{1.14}
\begin{tabular*}{\linewidth}{@{\extracolsep{\fill}}lrrrrr@{}}
\toprule
Selector & Cases & GM & P5 & Min & Wins\\
\midrule
\measuredOperatorRows
\bottomrule
\end{tabular*}
\end{table}

Table~\ref{tab:op} (detailed in Appendix~\ref{app:op}) gives geometric means of per-case time ratios. \Gvr{} beats radix on every case, by 5.57$\times$ in geometric mean and by at least 1.52$\times$. Against the fastest stateless other selector it wins 9,703 of 9,746 cases (99.56\%, 1.49$\times$ GM). Across the 275 $(N,B)$ cells of Fig.~\ref{fig:operator}b--d, every layer-averaged geometric mean favors \gvr{}, spanning 1.03$\times$ on the longest V4 Flash rows ($N=262{,}127$, $B=128$) to 2.78$\times$ on the shortest V4 Pro rows ($N=1{,}027$, $B=1{,}024$).

On its 6,776 supported cases, HPC-Ops averages 1.80$\times$ \gvr{} time (2.48$\times$ Flash, 1.56$\times$ V3.2, 1.42$\times$ on its 366 sampled-route cases; 99.94\% \gvr{} wins). All 43 single-case stateless losses fall inside 18 cells at $B\ge128$ (circled in Fig.~\ref{fig:operator}b--d): 23 go to DeepSelect on long large-batch rows (min 0.85$\times$), 16 to conditionally exact SGLang transform-only without overflow-rescan cost (min 0.92$\times$), and four V3.2 cases to HPC-Ops (min 0.73$\times$; per-baseline counts and $(N,B)$ details in Appendix~\ref{app:op}).

Temporal GVR receives the true previous-step indices. Its time relative to \gvr{} is 1.62$\times$ overall, 1.54$\times$ at $B=1$ and 1.86$\times$ at $B=1{,}024$. Temporal GVR wins 31 cases; in 19 it uses $<$95\% of \gvr{} time, and all 19 have a measured first-threshold underfill. At $B=512$, Section~\ref{sec:recover}'s layer-40 row takes 116.0\us{} (\gvr{}) vs.\ 79.7\us{} (temporal); one-pass layer 44 takes 72.7\us{}.

\subsection{Where the time goes}\label{sec:mech}
We explain the difference with counters from the streaming kernel, the roofline, and three ablations.
\begin{figure}[htbp]
\centering
\includegraphics[width=.82\linewidth]{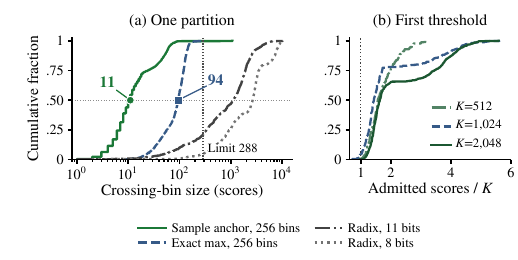}
\caption{B200 empirical CDFs. (a) Each method partitions the same candidates on 2,342 first-pass successes. Markers show the median crossing-bin sizes for two 256-bin schemes. The vertical line marks the 288-score direct-ranking limit. (b) First-pass admissions for all 2,372 nonsplit streaming cases. Values below one require a retry.}\label{fig:binning}
\end{figure}

\emph{One partition leaves 11 scores.} Across 2,342 first-pass successes from 560 distinct rows, changing only the upper edge of 256 bins from the exact maximum to the sample-derived $H$ reduces the median crossing-bin size from 94 to 11 (Fig.~\ref{fig:binning}a). The 90th percentile is 55. The bin fits the 96- and 288-entry direct-ranking limits in 99.7\% and 99.9\% of cases, respectively. The leading 11 and 8 radix bits leave medians of 1,121.5 and 2,662.5 scores, requiring further passes.

\emph{The guess is usually right the first time.} The first floor sufficed in 2,342 of 2,372 nonsplit streaming cases (Fig.~\ref{fig:binning}b). The other 30 (1.26\%) needed a second floor (Appendix~\ref{app:risk}). On this nonsplit streaming path, \gvr{} lost to the fastest stateless alternative in 20 of 30 retries but in only 22 of 2,342 first-pass successes (all 22 to DeepSelect; Table~\ref{tab:lossbreak} in Appendix~\ref{app:op}). The 30 retries came from ten distinct rows at three batch sizes ($B\in\{256,512,1{,}024\}$). First-floor admissions have a median of $1.57K$; 90\% admit at most $3.98K$, and the maximum is $5.62K$ (at most 74.7\% of the staging slab). At $B=1$ all 173 rows on the split main family passed on the first floor, with mean admissions of $2.54K$--$3.11K$.

\begin{table}[htbp]
\caption{B200 mechanism ablations on streaming cases (FP32). The three controls measure distinct quantities and are not additive.}\label{tab:ablation}
\centering\small\setlength{\tabcolsep}{4pt}\renewcommand{\arraystretch}{1.14}
\begin{tabular*}{\linewidth}{@{\extracolsep{\fill}}lll@{}}
\toprule
B200 control & Scope & Effect\\
\midrule
Sampled $H$ vs.\ exact max & 2,342 1st-pass & 1.028$\times$ GM speedup\\
Defer histogram updates & 1,252 affected & $+$1.35\% cold time\\
Stage lower floor early & Retry threshold & 29.3\% vs.\ 1.26\% meas.\\
\bottomrule
\end{tabular*}
\end{table}

\emph{Ablations.} Table~\ref{tab:ablation} summarizes three B200 controls (per-case statistics and named outliers in Appendix~\ref{app:risk}). With the same admitted candidates, 256 bins and both upper bounds precomputed, the sampled upper bound reduced the median crossing-bin size from 94 scores to 11. The timing benefit was smaller (1.028$\times$ GM) and varied by input: on one short row, runtime rose by 12.55\% even as the bin shrank. Deferring histogram updates until after staging added 1.35\% cold time on the 1,252 affected cases, and staging the lower floor early breaks even only at a 29.3\% retry rate against the observed 1.26\% (30/2,372).

\begin{figure}[htbp]
\centering
\includegraphics[width=.86\linewidth]{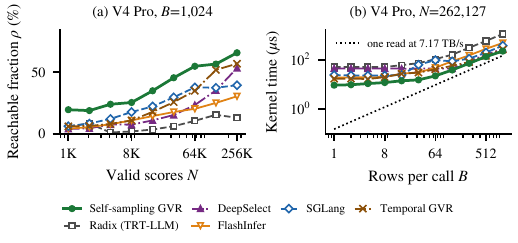}
\caption{(a) Fraction $\rho$ of the measured 7.17\,TB/s B200 read bandwidth reached at $B=1{,}024$ by each selector on V4 Pro rows. (b) Kernel time on 262,127-score V4 Pro rows versus batch size; the dotted line is one read of the input at the roof. Fig.~\ref{fig:rooflinemodels} and Table~\ref{tab:roofline} show V4 Flash and V3.2.}\label{fig:roofline}
\end{figure}

\emph{Distance from the roof.} At $B=1{,}024$, \gvr{} averages 38.4--42.2\% of the measured 7.17\,TB/s B200 read bandwidth across the three models (40.6\% Flash, 38.4\% Pro, 42.2\% V3.2; peaks 63.7--75.1\%; full eight-selector breakdown in Table~\ref{tab:roofline}, Appendix~\ref{app:op}). On the longest V4 Pro rows ($N=262{,}127$), \gvr{} takes 9.2, 22.1 and 228.2\us{} at $B=1$, 64 and 1,024---1.52$\times$ the minimum single-read-and-output bound at $B=1{,}024$ (Fig.~\ref{fig:roofline}b). Separately, Nsight Compute hardware counters on three long rows measure 67.6--84.0\% of peak DRAM throughput at $B=1{,}024$ (0.7--1.2\% at $B=1$), a hardware-utilization ratio whose traffic and denominator differ from the minimum-traffic $\rho$ in Eq.~\eqref{eq:rho}.

\subsection{Performance portability}\label{sec:porteval}
\begin{table}[htbp]
\caption{FP32 on 9,746 inputs per GPU (24-call cold medians, distinct from Table~\ref{tab:op}'s 10-call means). Clk is the reported device maximum SM clock (MHz); tests run at default clocks. $S=T_{\mathrm{B200}}/T_{\mathrm{GPU}}$. Read bandwidth is measured separately (Table~\ref{tab:device}).}\label{tab:hw}
\centering\small\setlength{\tabcolsep}{4pt}\renewcommand{\arraystretch}{1.14}
\begin{tabular*}{\columnwidth}{@{\extracolsep{\fill}}lrrrrrr@{}}
\toprule
GPU & SMs & Clk & Read & Time (\us) & $S$ & Radix/GVR\\
\midrule
\measuredHardwareRows
\bottomrule
\end{tabular*}
\end{table}

\begin{figure}[htbp]
\centering
\includegraphics[width=.86\linewidth]{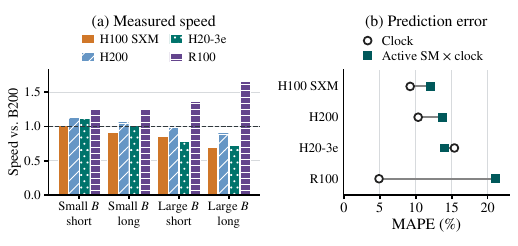}
\caption{FP32 portability from B200. (a) Measured speed by batch ($B\le32$ or $B\ge64$) and context ($\le64$K or $\ge128$K). (b) Mean absolute percentage error (MAPE) for two residual scaling rules on the same 560 streaming inputs at $B=1{,}024$. Lower is better.}\label{fig:portability}
\end{figure}

We use the same source, driver (620.70.10) and inputs on all five GPUs in Table~\ref{tab:hw}, including the 212-SM R100 (VR NVL72). BF16 and FP16 speed ratios differ from FP32 by at most 0.06 (Appendix~\ref{app:port}).

\emph{Speedup over radix.} GVR gains $4.98$--$6.10\times$ over same-GPU radix. H20-3e has the highest ratio, even though its GVR runs at $0.92\times$ B200 speed, because its radix takes $1.21\times$ as long. R100 gains $5.56\times$ over its own radix build and beats B200 on 9,742 inputs. Figure~\ref{fig:portability}a shows how speed varies by region. Table~\ref{tab:portdetail} also compares 275 cases using one Hopper/Blackwell radix binary.

\begingroup\clubpenalty=10000
\emph{Predicting speed from B200.} For each input of $s$-byte scores, we estimate the minimum transfer fraction $w$ from B200 time $T_B$ and independently measured read bandwidth $\mathrm{BW}_B$, then combine the target-to-B200 read-bandwidth ratio $r_{\mathrm{bw}}$ and residual rate $r_{\mathrm{res}}$ into a predicted speed $R_X$ and attainment $\eta_X$ (Appendix~\ref{app:model}):
\begin{gather}
Q=B(sN+4K),\qquad w=\min\!\Bigl(1,\frac{Q}{\mathrm{BW}_B\,T_B}\Bigr),\nonumber\\
R_X=\Bigl(\frac{w}{r_{\mathrm{bw}}}+\frac{1-w}{r_{\mathrm{res}}}\Bigr)^{-1},\qquad \eta_X=\frac{T_B/T_X}{R_X}.\label{eq:model}
\end{gather}
Here $r_{\mathrm{res}}$ is either the maximum SM clock ratio or active-SM count times clock ratio; target selector timings enter only when scoring predictions, and the residual absorbs extra memory traffic, synchronization and execution. Predictions coincide at $B=1$. On 560 inputs at $B=1{,}024$, clock scaling yields lower MAPE on H100 SXM, H200 and R100, while active-SM scaling is better on H20-3e (Fig.~\ref{fig:portability}b). Under die-local read references, R100 reaches $1.695\times$ B200 speed versus $1.642\times$ (clock) and $2.030\times$ (active SMs), an 83.5\% ratio of geometric means; per-input MAPE is 4.90\% and 21.14\%. In a separate paired retest with the full 212-SM launch and fixed per-input weights, changing only the R100 read-bandwidth reference (16.887 to 13.959\,TB/s) narrowed the MAPE gap between the two models from 16.1 to 2.2 percentage points (Table~\ref{tab:model}).\par\endgroup

\emph{Hopper parallelism and dispatch.} At $B=1{,}024$, all three Hopper GPUs use the main streaming family on 133 inputs. Here H20-3e reaches 97.2\% of H200's read bandwidth but only 78.2\% of its GVR throughput. They share a maximum SM clock but differ in SM count (78 vs.\ 132) and power limit (500 vs.\ 700\,W). Clock MAPE is 2.6\% on H100 SXM, 1.8\% on H200 and 27.3\% on H20-3e. Active-SM scaling lowers the H20-3e error to 12.0\%. On the other 427 inputs, H20-3e retains the main kernel. H100 SXM and H200 switch to the tall-batch kernel, where clock scaling underpredicts speed on average (MAPE 11.3\% and 13.0\%).

\emph{Rubin locality and execution.} On R100, die-local reads reach 88\% of peak, about twice the cross-die rate. Relative to a full launch, local splitting gives $1.058\times$ by kernel span on 560 large-batch inputs but $0.948\times$ on a separate 9,746-case FP32 grid (Fig.~\ref{fig:controls}b). A roughly 1\us{} stagger between launches offsets the benefit on short inputs. Tables~\ref{tab:hw} and~\ref{tab:portdetail} therefore use a single launch with default placement and no pre-sharding on every GPU. Across placements, instruction counts on four profiled inputs vary by less than 0.001\%. On the three longest inputs R100 uses 512--1,024 threads per CTA versus B200's 256 and executes $1.46$--$1.47\times$ as many warp instructions while reading up to 5.6\% fewer DRAM bytes. These profiles compare different launch plans and cannot isolate an instruction-set effect (Appendices~\ref{app:port} and~\ref{app:model}).

\subsection{End-to-end inference}\label{sec:e2e}
We measure how selector gains carry through attention, MoE layers and communication, first in GB300 AgentX serving and then in paired single-request decode runs on eight B200 GPUs.

\begin{figure}[htbp]
\centering
\includegraphics[width=.86\linewidth]{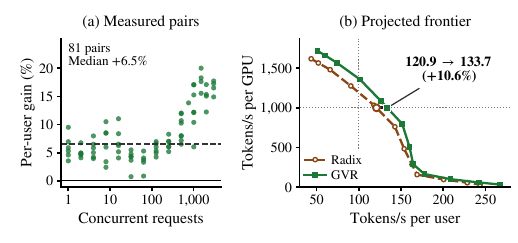}
\caption{AgentX on GB300 with DeepSeek-V4 Pro (NVFP4). (a) Measured generation gains for 81 valid pairs matched by topology, speculation depth and concurrency (median $+6.5\%$). (b) Projected service frontiers combine measured stage rates under continuous allocation; at 1,000 output tokens/s/GPU the per-user gain is 10.6\%.}\label{fig:agentx}
\end{figure}

\emph{Agentic serving.} AgentX replays recorded multi-turn agent conversations with growing shared prefixes~\cite{agentx}. We served DeepSeek-V4 Pro (NVFP4) on GB300 GPUs with disaggregated context and generation workers~\cite{distserve,splitwise} and speculative decoding ($\approx$155K input tokens, 96\% KV reuse, 1,030 output tokens), timing each stage separately with radix and \gvr{}. Across all 81 valid generation configurations, \gvr{} improved per-user output rate (median $+$6.5\%, Fig.~\ref{fig:agentx}a; 5.2\% at $\le 8$ and 16.8\% above 1,024 concurrent requests across topologies and speculation depths). Across 21 valid context configurations, median throughput/GPU rose 2.7\% and P90 TTFT fell 3.5\%. One generation and one context configuration were excluded due to transient cluster instability (Appendix~\ref{app:agentx}).

A disaggregated deployment chooses the ratio of context to generation GPUs. If $G$ generation GPUs deliver $Q$ output tokens/s and each context GPU completes $a$ requests/s of $L$ output tokens, the output rate per GPU is
\begin{equation}
Y=\frac{Q}{G+Q/(La)}.
\label{eq:frontier}\end{equation}
Using the measured $a=2.215$ (radix) and 2.265 (\gvr{}) requests/s per GPU and each generation configuration's $Q$, we obtain the frontiers of Fig.~\ref{fig:agentx}b. At 1,000 output tokens/s per GPU, the frontier projects a per-user rate increase from 120.9 to 133.7 tokens/s (10.6\%, rising to 26.6\% at 1,400 tokens/s/GPU in Table~\ref{tab:agentx}); the generation stage contributes 9.8 of the 10.6 points (sensitivity bounds and secondary targets in Appendix~\ref{app:agentx}). These frontiers allow fractional GPU allocation and do not test request-level latency targets.

\begin{table}[htbp]
\caption{Decode time per output token (ms) on eight B200 GPUs (TEP8), 68,656 input tokens, batch 1, without speculation (MTP 0) and with three speculative tokens (MTP 3); 4--7 paired runs per cell, 34 in total.}\label{tab:tpot}
\centering\small\setlength{\tabcolsep}{4pt}\renewcommand{\arraystretch}{1.14}
\begin{tabular*}{\linewidth}{@{\extracolsep{\fill}}lrrrrrr@{}}
\toprule
 & \multicolumn{3}{c}{MTP 0} & \multicolumn{3}{c}{MTP 3}\\
\cmidrule(lr){2-4}\cmidrule(l){5-7}
Model & Radix & GVR & Red. & Radix & GVR & Red.\\
\midrule
V3.2 & 11.87 & 9.65 & 18.7\% & 5.72 & 4.91 & 14.2\%\\
V4 Flash & 6.20 & 5.58 & 10.1\% & 2.90 & 2.65 & 8.4\%\\
V4 Pro & 10.55 & 9.57 & 9.2\% & 4.77 & 4.50 & 5.7\%\\
\bottomrule
\end{tabular*}
\end{table}

\emph{Decode latency.} On eight B200 GPUs (TEP8), we served DeepSeek-V3.2, V4 Flash and V4 Pro on a 68,656-token SWE-bench prompt~\cite{swebench} (1,024 output tokens, batch and concurrency 1, 34 back-to-back pairs; Table~\ref{tab:tpot}). \Gvr{} lowered time per output token in every pair, with smaller relative reductions under MTP~3 because verifying four tokens per step dilutes the selection share. As an end-to-end quality check on eight B200s, 5-shot GSM8K scores across the three models differed from radix by at most 0.27 percentage points (standard error $\approx$0.6 points; Appendix~\ref{app:agentx}).

\FloatBarrier
\section{Related Work}\label{sec:related}
\emph{GPU selection.} Radix and bucket selection are the basis of production GPU selectors~\cite{alabi,zhangsc23,radik}, including adaptive fused radix (AIR Top-K) and large-$K$ RadiK. Bitonic filtering~\cite{shanbhag}, delegate pruning~\cite{drtopk} and on-chip threshold search~\cite{rtopk} trade passes for ordered state, extra reductions or residency limits. SampleSelect~\cite{sampleselect} and Qrita~\cite{qrita} partition via sampled splitters or statistical pivots. Following Floyd--Rivest~\cite{floydrivest,floydrivest489} and Kiwiel~\cite{kiwiel}, \gvr{} samples before partitioning. It reads sector-aligned windows inside the kernel, scales sample size with $N/A$ to target a fixed tail count, and uses a second rank to focus 256 bins.

\begin{table}[htbp]
\caption{Exact top-$K$ selectors for sparse attention that predict a threshold and certify it. Dates are first arXiv versions.}\label{tab:lineage}
\centering\small\setlength{\tabcolsep}{4pt}\renewcommand{\arraystretch}{1.14}
\begin{tabular}{@{}>{\raggedright\arraybackslash}p{0.23\linewidth}>{\raggedright\arraybackslash}p{0.3\linewidth}>{\raggedright\arraybackslash}p{\dimexpr0.47\linewidth-4\tabcolsep}@{}}
\toprule
Selector & Prediction source & Certification and refinement\\
\midrule
Temporal GVR~\cite{temporalGVR2026},\newline Apr.\ 2026 & previous step's top-$K$ indices & exact counts at trial thresholds; on-chip refinement\\
LiteTopK~\cite{litetopk},\newline Jul.\ 2026 & key-subset score range inside indexer & filter during scoring; select among survivors\\
HPC-Ops~\cite{hpcops},\newline Sep.\ 2026 & fixed-stride view of the row & full-row count/collect; FP32 radix on frontier\\
DoSA~\cite{dosa},\newline Sep.\ 2026 & seed-set lower bound & score upper bounds skip keys; exact selection\\
\Gvr{} \mbox{(this work)} & sector-aligned current-row sample (2 ranks) & one pass of 256 bin counts; direct ranking\\
\bottomrule
\end{tabular}
\end{table}

\emph{Threshold prediction for sparse attention.} Temporal GVR~\cite{temporalGVR2026} introduced predict-then-certify selection (Table~\ref{tab:lineage}). LiteTopK~\cite{litetopk} and DoSA~\cite{dosa} push prediction into the indexer to skip low keys, whereas DeepSelect streams scores through a bounded buffer with a rising threshold~\cite{deepselect}. Concurrent HPC-Ops Top-K~\cite{hpcops} (Section~\ref{sec:op}) predicts from a fixed-stride view and refines with FP32 radix digits. \Gvr{} instead focuses 256 bins with a second upper rank (leaving tens of scores), shares rows across clusters/waves via count-derived offsets, and covers decode/prefill on Hopper--Rubin with one planner; fused-indexer methods can reuse this calibration. Learning-augmented algorithms similarly verify fallible predictions to retain worst-case guarantees~\cite{algpred}.

\emph{Sparse attention.} GLM-5 and 24 of Kimi K3.1 Pro's 93 layers also use DSA-style selection~\cite{glm5,kimik31}. Native sparse, block and page-level methods~\cite{nsa,moba,quest} still face this bottleneck if they need exact top-$K$ on long rows.

\section{Discussion and Limitations}\label{sec:disc}
\emph{Scope.} The grid uses captured DeepSeek rows. The contract and proof extend to GLM-5 and Kimi K3.1 Pro, both unmeasured. Row replication isolates batch size. Single-request decode uses one 68K prompt. AgentX combines measured stages under fractional allocation. LiteTopK and DoSA change the indexer interface, precluding drop-in tests.

\emph{When the guess fails.} Against the precomputed exact-maximum control, top-bin saturation and short-row variance can slow individual cases (Section~\ref{sec:mech}, Appendix~\ref{app:risk}). Underfilled first thresholds account for all 19 cases where temporal GVR saves $>$5\% and three of the four where HPC-Ops wins. The first window oversamples winners (Appendix~\ref{app:risk}), and the 1.26\% retry rate is grid-specific.

\emph{Active-SM scaling.} At $B=1{,}024$, H20-3e and R100 attain 116.5\% and 83.5\% of the active-SM prediction. With matched 256-thread plans and one to three full waves on each GPU (294 inputs), row throughput reaches 101.6--102.9\% and 94.6--97.9\%, respectively (Appendix~\ref{app:model}). Batch size varies, so neither gap isolates a hardware cause.

\emph{Other modes.} For BF16/FP16, exactness applies to 16-bit values (BF16 rounding creates rank-$K$ ties in 768 of 886 rows vs.\ none in FP32). Deterministic tie-breaking and fixed output order cost 10.7--16.9\% on B200 (Appendix~\ref{app:modes}).

\emph{Artifacts.} We will open-source all GVR code used in this study, including the selection kernels, dispatch planner, framework integration, benchmark tools and plotting scripts. We will also release the captured rows and timings (Appendix~\ref{app:repro}).

\section{Conclusion}\label{sec:concl}

\Gvr{} uses a stateless prediction from the current row in prefill and decode. Full-row counts, complete staging, exact refinement and recovery keep selection exact.

GVR outperformed radix on five GPUs across three generations. Prediction errors reflect parallelism and dispatch on Hopper and read-bandwidth calibration on Rubin. On dual-die Rubin, only large, bandwidth-bound inputs gain enough from local reads to offset cross-stream launch costs.

Across 81 valid AgentX configurations on GB300, the median per-user gain over radix was 6.5\%. We project 10.6\% at 1,000\,output tokens/s/GPU under continuous allocation. Fixed allocations with request-level latency targets remain untested.

\section*{Use of Generative AI}
Claude Opus assisted the authors with manuscript drafting. OpenAI Codex helped explain why sampling alone cannot certify the threshold (Section~\ref{sec:verify}), refine the worked example (Section~\ref{sec:recover}) and analyze AgentX sensitivity (Appendix~\ref{app:agentx}). Google Gemini helped report GSM8K results in Section~\ref{sec:e2e} and Appendix~\ref{app:agentx}. AI tools also assisted with editing, preparing plotting scripts, rerunning operator benchmarks (Section~\ref{sec:eval}) and testing GPU memory locality across the full grid (Appendix~\ref{app:port}). The authors designed and implemented the algorithm and are responsible for verifying the text, code and results.

\FloatBarrier
\begingroup
\footnotesize
\setlength{\parskip}{0pt}
\apptocmd{\thebibliography}{\raggedright\setlength{\itemsep}{0.9pt}\setlength{\parsep}{0pt}}{}{}
\bibliographystyle{IEEEtran}
\bibliography{references}

@misc{deepseekv32,
  author={{DeepSeek-AI}},
  title={{DeepSeek-V3.2}: Pushing the Frontier of Open Large Language Models},
  year={2025}, howpublished={arXiv:2512.02556},
  doi={10.48550/arXiv.2512.02556}, note={{\paperdoi{10.48550/arXiv.2512.02556}}}
}

@misc{deepseekv4,
  author={{DeepSeek-AI}},
  title={{DeepSeek-V4}: Towards Highly Efficient Million-Token Context Intelligence},
  year={2026}, howpublished={arXiv:2606.19348},
  doi={10.48550/arXiv.2606.19348}, note={{\paperdoi{10.48550/arXiv.2606.19348}}}
}

@misc{nsa,
  author={Yuan, Jingyang and Gao, Huazuo and Dai, Damai and Luo, Junyu and Zhao, Liang and Zhang, Zhengyan and Xie, Zhenda and Wei, Y. X. and Wang, Lean and Xiao, Zhiping and Wang, Yuqing and Ruan, Chong and Zhang, Ming and Liang, Wenfeng and Zeng, Wangding},
  title={Native Sparse Attention: Hardware-Aligned and Natively Trainable Sparse Attention},
  year={2025}, howpublished={arXiv:2502.11089},
  doi={10.48550/arXiv.2502.11089}, note={{\paperdoi{10.48550/arXiv.2502.11089}}}
}

@inproceedings{quest,
  author={Tang, Jiaming and Zhao, Yilong and Zhu, Kan and Xiao, Guangxuan and Kasikci, Baris and Han, Song},
  title={{QUEST}: Query-Aware Sparsity for Efficient Long-Context {LLM} Inference},
  booktitle={Proc. 41st Int. Conf. on Machine Learning (ICML)}, pages={47901--47911}, year={2024}
}

@misc{moba,
  author={Lu, Enzhe and Jiang, Zhejun and Liu, Jingyuan and Du, Yulun and Jiang, Tao and Hong, Chao and Liu, Shaowei and He, Weiran and Yuan, Enming and Wang, Yuzhi and others},
  title={{MoBA}: Mixture of Block Attention for Long-Context {LLMs}},
  year={2025}, howpublished={arXiv:2502.13189},
  doi={10.48550/arXiv.2502.13189}, note={{\paperdoi{10.48550/arXiv.2502.13189}}}
}

@misc{temporalGVR2026,
  author={Cheng, Long and Zhao, Ritchie and Liu, Timmy and Li, Mindy and Qiao, Xianjie and Duan, Kefeng and Chen, Yu-Jung and Chen, Xiaoming and Darvish Rouhani, Bita and Yang, June},
  title={Guess-Verify-Refine: Data-Aware Top-{K} for Sparse-Attention Decoding on {Blackwell} via Temporal Correlation},
  year={2026}, howpublished={arXiv:2604.22312},
  doi={10.48550/arXiv.2604.22312}, note={{\paperdoi{10.48550/arXiv.2604.22312}}}
}

@misc{litetopk,
  author={Yin, Ziqi and Gao, Jianyang and Yin, Peiqi and Li, Jiangneng and Cong, Gao},
  title={{LiteTopK}: Exploiting the Curse of Dimensionality for a Fused Indexer-{TopK} Kernel in Long-Context Sparse Attention},
  year={2026}, howpublished={arXiv:2607.11976},
  doi={10.48550/arXiv.2607.11976}, note={{\paperdoi{10.48550/arXiv.2607.11976}}}
}

@misc{hpcops,
  author={Liu, Siran and Xue, Yang and Tang, Theo and Shao, Changxu and Cheng, Qian and Ren, Haimeng and Jiang, Donghua and Ming, Haipeng and Ding, Lehua and Lin, Zhonghan and Wei, Shengying and Liu, Wei and Liu, Kai and Zhu, Jianchen},
  title={Sample-Guided Exact Top-{K} Selection for Long-Context Sparse Attention},
  year={2026}, howpublished={arXiv:2609.08450},
  doi={10.48550/arXiv.2609.08450}, note={{\paperdoi{10.48550/arXiv.2609.08450}}}
}

@misc{dosa,
  author={Meng, Fanxu and Fang, Taosong},
  title={{DoSA}: Dots Sparse Attention},
  year={2026}, howpublished={arXiv:2610.13990},
  doi={10.48550/arXiv.2610.13990}, note={{\paperdoi{10.48550/arXiv.2610.13990}}}
}

@misc{deepselect,
  author={{DeepSeek-AI}},
  title={{DeepSelect}: {TopK} Kernels for {DeepSeek} Sparse Attention ({DSA}) and Samplers},
  year={2026}, howpublished={GitHub repository, release v1.0.0}
}

@inproceedings{qrita,
  author={Park, Jongseok and Kim, Sunga and Cheung, Alvin and Stoica, Ion},
  title={{Qrita}: High-Performance Top-$k$ and Top-$p$ Algorithm for {GPUs} Using Pivot-Based Truncation and Selection},
  booktitle={Advances in Neural Information Processing Systems (NeurIPS)}, year={2026}
}

@article{floydrivest,
  author={Floyd, Robert W. and Rivest, Ronald L.},
  title={Expected Time Bounds for Selection},
  journal={Communications of the ACM}, volume={18}, number={3}, pages={165--172}, year={1975},
  doi={10.1145/360680.360691}, note={{\paperdoi{10.1145/360680.360691}}}
}

@article{floydrivest489,
  author={Floyd, Robert W. and Rivest, Ronald L.},
  title={Algorithm 489: The Algorithm {SELECT}---for Finding the $i$th Smallest of $n$ Elements},
  journal={Communications of the ACM}, volume={18}, number={3}, pages={173}, year={1975},
  doi={10.1145/360680.360694}, note={{\paperdoi{10.1145/360680.360694}}}
}

@misc{kiwiel,
  author={Kiwiel, Krzysztof C.},
  title={Randomized Selection with Quintary Partitions},
  year={2003}, howpublished={arXiv:cs/0312055},
  doi={10.48550/arXiv.cs/0312055}, note={{\paperdoi{10.48550/arXiv.cs/0312055}}}
}

@article{sampleselect,
  author={Ribizel, Tobias and Anzt, Hartwig},
  title={Parallel Selection on {GPUs}},
  journal={Parallel Computing}, volume={91}, pages={102588}, year={2020},
  doi={10.1016/j.parco.2019.102588}, note={{\paperdoi{10.1016/j.parco.2019.102588}}}
}

@inproceedings{zhangsc23,
  author={Zhang, Jingrong and Naruse, Akira and Li, Xipeng and Wang, Yong},
  title={Parallel Top-{K} Algorithms on {GPU}: A Comprehensive Study and New Methods},
  booktitle={Proc. Int. Conf. for High Performance Computing, Networking, Storage and Analysis (SC)}, year={2023},
  doi={10.1145/3581784.3607062}, note={{\paperdoi{10.1145/3581784.3607062}}}
}

@inproceedings{radik,
  author={Li, Yifei and Zhou, Bole and Zhang, Jiejing and Wei, Xuechao and Li, Yinghan and Chen, Yingda},
  title={{RadiK}: Scalable and Optimized {GPU}-Parallel Radix Top-k Selection},
  booktitle={Proc. 38th ACM Int. Conf. on Supercomputing (ICS)}, pages={537--548}, year={2024},
  doi={10.1145/3650200.3656596}, note={{\paperdoi{10.1145/3650200.3656596}}}
}

@inproceedings{drtopk,
  author={Gaihre, Anil and Zheng, Da and Weitze, Scott and Li, Lingda and Song, Shuaiwen Leon and Ding, Caiwen and Li, Xiaoye S. and Liu, Hang},
  title={{Dr. Top-k}: Delegate-Centric Top-k on {GPUs}},
  booktitle={Proc. Int. Conf. for High Performance Computing, Networking, Storage and Analysis (SC)}, year={2021},
  doi={10.1145/3458817.3476141}, note={{\paperdoi{10.1145/3458817.3476141}}}
}

@inproceedings{rtopk,
  author={Xie, Xi and Luo, Yuebo and Peng, Hongwu and Ding, Caiwen},
  title={{RTop-K}: Ultra-Fast Row-Wise Top-K Selection for Neural Network Acceleration on {GPUs}},
  booktitle={Proc. Int. Conf. on Learning Representations (ICLR)}, year={2025}
}

@inproceedings{shanbhag,
  author={Shanbhag, Anil and Pirk, Holger and Madden, Samuel},
  title={Efficient Top-{K} Query Processing on Massively Parallel Hardware},
  booktitle={Proc. Int. Conf. on Management of Data (SIGMOD)}, pages={1557--1570}, year={2018},
  doi={10.1145/3183713.3183735}, note={{\paperdoi{10.1145/3183713.3183735}}}
}

@article{alabi,
  author={Alabi, Tolu and Blanchard, Jeffrey D. and Gordon, Bradley and Steinbach, Russel},
  title={Fast k-Selection Algorithms for Graphics Processing Units},
  journal={ACM Journal of Experimental Algorithmics}, volume={17}, pages={4.2:1--4.2:29}, year={2012},
  doi={10.1145/2133803.2345676}, note={{\paperdoi{10.1145/2133803.2345676}}}
}

@inproceedings{flashinfer,
  author={Ye, Zihao and Chen, Lequn and Lai, Ruihang and Lin, Wuwei and Zhang, Yineng and Wang, Stephanie and Chen, Tianqi and Kasikci, Baris and Grover, Vinod and Krishnamurthy, Arvind and Ceze, Luis},
  title={{FlashInfer}: Efficient and Customizable Attention Engine for {LLM} Inference Serving},
  booktitle={Proc. Machine Learning and Systems (MLSys)}, year={2025}
}

@inproceedings{sglang,
  author={Zheng, Lianmin and Yin, Liangsheng and Xie, Zhiqiang and Sun, Chuyue and Huang, Jeff and Yu, Cody Hao and Cao, Shiyi and Kozyrakis, Christos and Stoica, Ion and Gonzalez, Joseph E. and Barrett, Clark and Sheng, Ying},
  title={{SGLang}: Efficient Execution of Structured Language Model Programs},
  booktitle={Advances in Neural Information Processing Systems (NeurIPS)}, year={2024},
  doi={10.52202/079017-2000}, note={{\paperdoi{10.52202/079017-2000}}}
}

@misc{trtllm,
  author={{NVIDIA}},
  title={{TensorRT-LLM}},
  year={2026}, howpublished={Open-source inference library}
}

@article{roofline,
  author={Williams, Samuel and Waterman, Andrew and Patterson, David},
  title={Roofline: An Insightful Visual Performance Model for Multicore Architectures},
  journal={Communications of the ACM}, volume={52}, number={4}, pages={65--76}, year={2009},
  doi={10.1145/1498765.1498785}, note={{\paperdoi{10.1145/1498765.1498785}}}
}

@manual{cudapg,
  author={{NVIDIA Corporation}},
  title={{CUDA C++ Programming Guide}: Thread Block Clusters and Distributed Shared Memory},
  year={2026}
}

@incollection{algpred,
  author={Mitzenmacher, Michael and Vassilvitskii, Sergei},
  title={Algorithms with Predictions},
  booktitle={Beyond the Worst-Case Analysis of Algorithms}, editor={Roughgarden, Tim},
  publisher={Cambridge University Press}, pages={646--662}, year={2021},
  doi={10.1017/9781108637435.037}, note={{\paperdoi{10.1017/9781108637435.037}}}
}

@misc{agentx,
  author={{SemiAnalysis} and {NVIDIA AIPerf}},
  title={{InferenceX AgentX} Benchmark: Multi-Turn Agentic Coding Trace Replay},
  year={2026}, howpublished={Benchmark and AIPerf scenario documentation}
}

@inproceedings{distserve,
  author={Zhong, Yinmin and Liu, Shengyu and Chen, Junda and Hu, Jianbo and Zhu, Yibo and Liu, Xuanzhe and Jin, Xin and Zhang, Hao},
  title={{DistServe}: Disaggregating Prefill and Decoding for Goodput-Optimized Large Language Model Serving},
  booktitle={Proc. 18th USENIX Symp. on Operating Systems Design and Implementation (OSDI)}, year={2024}
}

@inproceedings{splitwise,
  author={Patel, Pratyush and Choukse, Esha and Zhang, Chaojie and Shah, Aashaka and Goiri, {\'I}{\~n}igo and Maleki, Saeed and Bianchini, Ricardo},
  title={Splitwise: Efficient Generative {LLM} Inference Using Phase Splitting},
  booktitle={Proc. 51st ACM/IEEE Int. Symp. on Computer Architecture (ISCA)}, year={2024},
  doi={10.1109/ISCA59077.2024.00019}, note={{\paperdoi{10.1109/ISCA59077.2024.00019}}}
}

@inproceedings{swebench,
  author={Jimenez, Carlos E. and Yang, John and Wettig, Alexander and Yao, Shunyu and Pei, Kexin and Press, Ofir and Narasimhan, Karthik},
  title={{SWE}-bench: Can Language Models Resolve Real-World {GitHub} Issues?},
  booktitle={Proc. Int. Conf. on Learning Representations (ICLR)}, year={2024}
}

@misc{glm5,
  author={{GLM-5 Team}},
  title={{GLM-5}: From Vibe Coding to Agentic Engineering},
  year={2026}, howpublished={arXiv:2602.15763},
  doi={10.48550/arXiv.2602.15763}, note={{\paperdoi{10.48550/arXiv.2602.15763}}}
}

@misc{kimik31,
  author={{Moonshot AI}},
  title={{Kimi K3.1 Pro}},
  year={2026}, howpublished={Model card, Hugging Face}
}
\endgroup

\clearpage
\appendix
\section{Temporal overlap of consecutive top-K sets}\label{app:overlap}
Table~\ref{tab:overlap} gives the overlap between the top-$K$ set of a decode step and that of the previous step, after mapping the previous indices into current coordinates (V3.2 shifts them by one position; V4 keeps compressed coordinates). Each layer is averaged over its decode steps near 64K tokens, and layers carry equal weight; P10--P90 and min--max describe the layer means, not individual transitions.

\begin{table}[htbp]
\caption{Per-layer mean overlap of consecutive top-$K$ sets; the mean, 10th--90th percentiles and range are taken over layers.}\label{tab:overlap}
\centering\small\setlength{\tabcolsep}{4pt}\renewcommand{\arraystretch}{1.14}
\begin{tabular*}{\linewidth}{@{\extracolsep{\fill}}llrrrr@{}}
\toprule
Indexer & Input & Layers & Mean & P10--P90 & Min--max\\
\midrule
V4 Pro & SWE-bench & 30 & 71.5\% & 60.3--82.6\% & 57.1--85.0\%\\
V4 Pro & random tokens & 30 & 57.9\% & 33.6--80.4\% & 28.4--86.7\%\\
V4 Flash & SWE-bench & 21 & 62.8\% & 53.4--73.3\% & 53.2--83.7\%\\
V4 Flash & random tokens & 21 & 52.8\% & 30.7--74.7\% & 25.9--81.3\%\\
V3.2 & SWE-bench & 61 & 47.4\% & 37.9--59.7\% & 5.7--70.7\%\\
V3.2 & random tokens & 61 & 46.0\% & 33.1--62.2\% & 6.0--67.9\%\\
\bottomrule
\end{tabular*}
\end{table}

\section{Planner settings and the sampling model}\label{app:risk}
Table~\ref{tab:risk} gives hypergeometric tail estimates using the realized sample size, rank and capacity of each nonsplit streaming configuration. The model assumes uniform sampling without replacement. Underfill occurs when the threshold admits fewer than $K$ scores, and overflow when it admits more than $B_c$. For shared-GPU $K=512$, the case-weighted mean underfill estimate is 1.48\%. At $N=16{,}387$, 32,771 and 65,538 the estimates are 2.25\%, 2.35\% and 2.48\%, respectively, because the realized rank is 31. In the one-row-per-wave setting all rows fit within one wave of 148 SMs. For each $K$ we report the number of cases, retry rate and median first-floor admissions in units of $K$. The final statistic is the median crossing-bin size on first-pass successes. $K=512$ (399 cases), 0.75\%, 1.57$K$, 6; $K=1,024$ (570 cases), 4.21\%, 1.44$K$, 7; $K=2,048$ (1,403 cases), 0.21\%, 1.63$K$, 15.%
 Fig.~\ref{fig:binning} counts row--batch pairs ($B=64$--1,024, one CTA per row). Each CDF gives the fraction at or below $x$. Panel (b) shows retries below one. Per $K$ the first floor admits a 90th percentile of $2.34K$, $3.90K$ and $4.13K$ and at most $3.15K$, $5.62K$ and $5.60K$, below 40\%, 60\% and 75\% of the staging capacity of 4,096 to 16,384 slots. In panel (a) the sample-anchored bin stays below the 288-entry streaming gate in 99.9\% of configurations, whereas 8 radix bits leave a 90th percentile of 7,543 scores. At $K=2{,}048$, usable capacity is 6,144 for $B=512$ or 1,024, 7,168 for $B=256$ and 15,360 for $B=64$ or 128. For $K=2{,}048$ at $B=256$, 512 and 1,024, the same captured row required a retry at all three batch sizes (3/915 configurations, 1/305 distinct rows, 0.33\%). At $K=1{,}024$, the 450 configurations with 4,096 slots cover 150 captured rows at three batch sizes (256, 512 and 1,024). The idealized underfill probability averages 0.95\%. The same eight rows required retries at each batch size (24/450 configurations, 8/150 distinct rows, 5.33\%). Fixed sampling windows can interact with positional structure in real scores. Window-stride rounding shifts realized $(S,r_A)$ to $(4{,}848,32)$ at $N=131{,}075$ and $(6{,}720,32)$ at $N=262{,}127$ for shared-GPU $K=512$, and to $(1{,}272,63)$ at $N=163{,}775$ for one-row-per-wave $K=2{,}048$. In 744 captured rows with $N\ge4$K, the first eight positions hold 4.98 winners on average, against 0.60 for eight uniform positions. No staging overflow was observed. Split-row launches use $c\in\{16,32,48\}$ and a margin of $A\ge 3K$ to $7K/2$, and can stage the lower floor during the same pass.

\begin{table}[htbp]
\caption{Planner settings of the streaming families and hypergeometric tail risks under uniform sampling without replacement using each configuration's realized $(S,r_A)$ and usable capacity $B_c$ (case-weighted mean $P_{\mathrm{under}}$, worst-case $P_{\mathrm{over}}$).}\label{tab:risk}
\centering\footnotesize\setlength{\tabcolsep}{3.0pt}\renewcommand{\arraystretch}{1.14}
\begin{tabular*}{\linewidth}{@{\extracolsep{\fill}}lrrrrr@{}}
\toprule
Launch & $A$ & \shortstack[r]{$c$\\($r_A$)} & $B_c$ & $P_{\mathrm{under}}$ & $P_{\mathrm{over}}$\\
\midrule
1 row/wave, $K{=}1{,}024$ & $4K$ & \shortstack[r]{64\\(63)} & 16,384 & $7.4{\times}10^{-20}$ & $\le\!1.9{\times}10^{-50}$\\[2pt]
1 row/wave, $K{=}2{,}048$ & $4K$ & \shortstack[r]{64\\(63)} & 15,360 & $5.8{\times}10^{-20}$ & $\le\!1.2{\times}10^{-9}$\\[2pt]
1 row/wave, $K{=}512$ & $2K$ & \shortstack[r]{32\\(31--32)} & 16,384 & 0.031\% & $\le\!5.4{\times}10^{-143}$\\[2pt]
shared, $K{=}1{,}024$ & $11K/8$ & \shortstack[r]{64\\(63)} & 4,096 & 0.95\% & $\le\!2.6{\times}10^{-27}$\\[2pt]
shared, $K{=}2{,}048$ & $11K/8$ & \shortstack[r]{64\\(63)} & 6,144/7,168 & 0.92\% & $\le\!3.4{\times}10^{-14}$\\[2pt]
shared, $K{=}512$ & $3K/2$ & \shortstack[r]{32\\(31--32)} & 4,096 & 1.48\% & $\le\!6.4{\times}10^{-18}$\\
\bottomrule
\end{tabular*}
\end{table}

\emph{Ablation distributions.} Across all three $K$ values, the 30 nonsplit retries come from 10 distinct rows (one at $K=512$, eight at $K=1{,}024$ and one at $K=2{,}048$), each retrying at $B\in\{256,512,1{,}024\}$. In the precomputed upper-anchor ablation (Table~\ref{tab:ablation}), the 2,342 first-pass successes yield a geometric-mean speedup of 1.028$\times$ over the exact maximum (median 1.009$\times$, P95 1.105$\times$; 1,834 wins, 283 losses, 225 ties). Individual regressions occur under top-bin saturation on \texttt{v4\_pro\_1024k\_L46} ($B=1{,}024$; $+$11.43\%, crossing bin growing from 31 to 1,074 scores) and on short row \texttt{v32\_16k\_L36} ($B=256$; $+$12.55\% despite its crossing bin shrinking from 78 to 17).

\section{Operator results by model and batch size}\label{app:op}
Table~\ref{tab:opdetail} breaks down Table~\ref{tab:op}. The advantage over radix grows from 5.91$\times$ at $B=1$ to 6.68$\times$ at $B=1{,}024$, and over temporal GVR from 1.54$\times$ to 1.86$\times$. All listed selectors cover all 9,746 cases except HPC-Ops, which supports $K\in\{512,2{,}048\}$ (6,776 cases) and omits V4 Pro ($K=1{,}024$). Among stateless alternatives, SGLang transform-only is fastest on 7,169 cases, HPC-Ops on 1,858, DeepSelect on 367 and FlashInfer on 352.

\emph{Single-case stateless losses.} Across all 9,746 cases, \gvr{} loses 43 times to the fastest stateless alternative, all inside 18 $(N,B)$ cells at $B\ge128$ (Fig.~\ref{fig:operator}b--d): DeepSelect wins 23 ($N\in\{131{,}075,262{,}127\}$, $B=128$--1,024; min 0.85$\times$), conditionally exact SGLang transform-only wins 16 ($B=256$--1,024, $N=32{,}771$--131,075; min 0.92$\times$) and HPC-Ops wins four V3.2 cases---three on underfilling row \texttt{v32\_256k\_L34} ($B=256$--1,024; min 0.73$\times$) and one non-streaming case at $N=8{,}207$, $B=1{,}024$ (0.98$\times$). Table~\ref{tab:lossbreak} cross-tabulates all 43 losses by execution path and retry status.

\begin{table}[htbp]
\caption{B200 single-case losses against the fastest stateless alternative by execution path and retry status (FP32, 9,746 cases).}\label{tab:lossbreak}
\centering\small\setlength{\tabcolsep}{4pt}\renewcommand{\arraystretch}{1.14}
\begin{tabular*}{\linewidth}{@{\extracolsep{\fill}}lrrrrr@{}}
\toprule
Path / status & Cases & Losses & DeepSel. & SGLang$^\dagger$ & HPC-Ops\\
\midrule
\measuredLossBreakdownRows
\bottomrule
\end{tabular*}
\end{table}

\begin{table}[htbp]
\caption{Geometric-mean time of each selector over self-sampling GVR on B200 by model and batch regime (FP32). $^\dagger$Conditionally exact (Section~\ref{sec:method}).}\label{tab:opdetail}
\centering\small\setlength{\tabcolsep}{4pt}\renewcommand{\arraystretch}{1.14}
\begin{tabular*}{\linewidth}{@{\extracolsep{\fill}}lrrrrr@{}}
\toprule
Selector & Flash & Pro & V3.2 & $B{=}1$ & $B{=}1{,}024$\\
\midrule
\measuredOpModelRows
\bottomrule
\end{tabular*}
\end{table}

\begin{table}[htbp]
\caption{B200 roofline efficiency $\rho$ at $B=1{,}024$ (\% of measured 7.17\,TB/s read bandwidth): mean (peak) across row lengths per model, complementing Fig.~\ref{fig:roofline}a and Fig.~\ref{fig:rooflinemodels}. $^\dagger$Conditionally exact.}\label{tab:roofline}
\centering\small\setlength{\tabcolsep}{4pt}\renewcommand{\arraystretch}{1.14}
\begin{tabular*}{\linewidth}{@{\extracolsep{\fill}}lrrr@{}}
\toprule
Selector & V4 Flash & V4 Pro & V3.2\\
\midrule
\measuredRooflineRows
\bottomrule
\end{tabular*}
\end{table}

\begin{figure}[htbp]
\centering
\includegraphics[width=.80\linewidth]{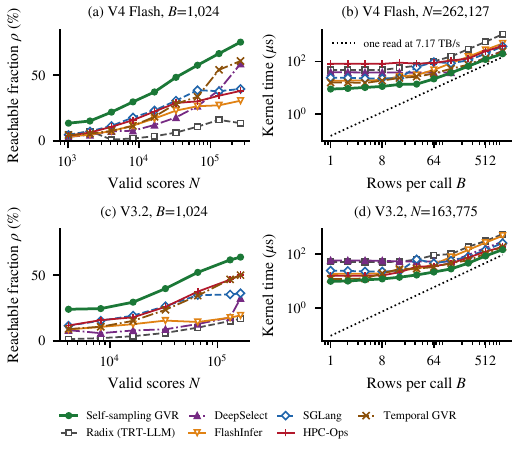}
\caption{Roofline view of Fig.~\ref{fig:roofline} for V4 Flash ($K=512$) and V3.2 ($K=2{,}048$): (a, c) fraction $\rho$ of the measured 7.17\,TB/s B200 read bandwidth at $B=1{,}024$; (b, d) kernel time on the longest row versus batch size. \Gvr{} averages 40.6\% and 42.2\% of the roof (peaks 75.1\% and 63.7\%); full selector summary in Table~\ref{tab:roofline}.}\label{fig:rooflinemodels}
\end{figure}

\section{Portability by precision and region}\label{app:port}
Table~\ref{tab:portdetail} groups FP32 cases by batch and context (S for small or short, L for large or long, as in Fig.~\ref{fig:portability}a). The 275-case comparison uses one radix binary for Hopper and Blackwell. R100 requires its own sm\_107 build. Table~\ref{tab:device} gives the five hardware configurations.
\begin{figure}[htbp]
\centering
\diagram{.78}{%
\begin{tikzpicture}[x=1mm,y=1mm,font=\scriptsize,inner sep=.45mm,
 arr/.style={-{Stealth[length=1.2mm]},line width=.44pt},
 head/.style={anchor=west,font=\scriptsize\bfseries},
 cell/.style={draw,line width=.4pt,rounded corners=.45mm,align=center,minimum height=7.3mm}]
\node[head] at (0,46) {(a) H100 SXM and H200 only \enspace$\vert$\enspace Tall batches};
\node[cell,fill=blue!5,minimum width=20mm] (prod) at (10.3,39) {1 producer warp\\streams scores};
\node[cell,fill=green!6,minimum width=22mm] (cons) at (72,39) {16 consumer warps\\select row $i$};
\foreach \i in {0,...,3} {\draw[fill=blue!10,thin] ({28+6.4*\i},37.1) rectangle ++(6.4,3.8);}
\draw[arr] (prod.east)--(27.7,39); \draw[arr] (53.8,39)--(cons.west);
\node at (40.8,43.1) {$4\times32$ KiB ring};
\draw[arr] (50.4,36.8)--(50.4,34.9)--(31.2,34.9)--(31.2,36.9);
\node at (41.5,31.6) {In parallel, one planner warp samples the next row.};
\draw[black!40] (0,28.7)--(83,28.7);
\node[head] at (0,26) {(b) R100 \enspace$\vert$\enspace FP32 speed relative to a full launch};
\node[cell,minimum width=25mm,fill=black!5] at (12.8,19) {Full launch\\212 SMs};
\node[cell,minimum width=23.5mm,fill=blue!5] at (46.5,19) {Die 0, 104 SMs\\local HBM};
\node[cell,minimum width=23.5mm,fill=blue!5] at (71.3,19) {Die 1, 104 SMs\\local HBM};
\node at (30,19) {vs.};
\node[anchor=west] at (0,11.5) {$B=1{,}024$ (560)};
\node[anchor=west] at (0,6.2) {Full grid (9,746)};
\foreach \x/\s in {30/0.92,49/1.00,68/1.08} {
 \draw[thin,black!40] (\x,4.3)--(\x,13.4);
 \node at (\x,1.9) {$\s\times$};}
\draw[densely dashed] (49,4.3)--(49,13.4);
\draw[line width=1.25pt,green!45!black] (49,11.5)--(62.775,11.5);
\fill[green!45!black] (62.775,11.5) circle (.83mm);
\draw[line width=1.25pt,blue!50!black] (49,6.2)--(36.65,6.2);
\draw[fill=white,thick] (35.87,5.42) rectangle (37.43,6.98);
\node[anchor=east] at (83.5,11.5) {$1.058\times$};
\node[anchor=east] at (83.5,6.2) {$0.948\times$};
\end{tikzpicture}%
}
\caption{Device-specific controls. (a) Warp roles in the persistent Hopper wrapper used on 19.4\% of FP32 cases on each 132-SM GPU. (b) R100 speedup from die-local splitting, measured as full-launch kernel span divided by split span (geometric means from two studies).}\label{fig:controls}
\end{figure}
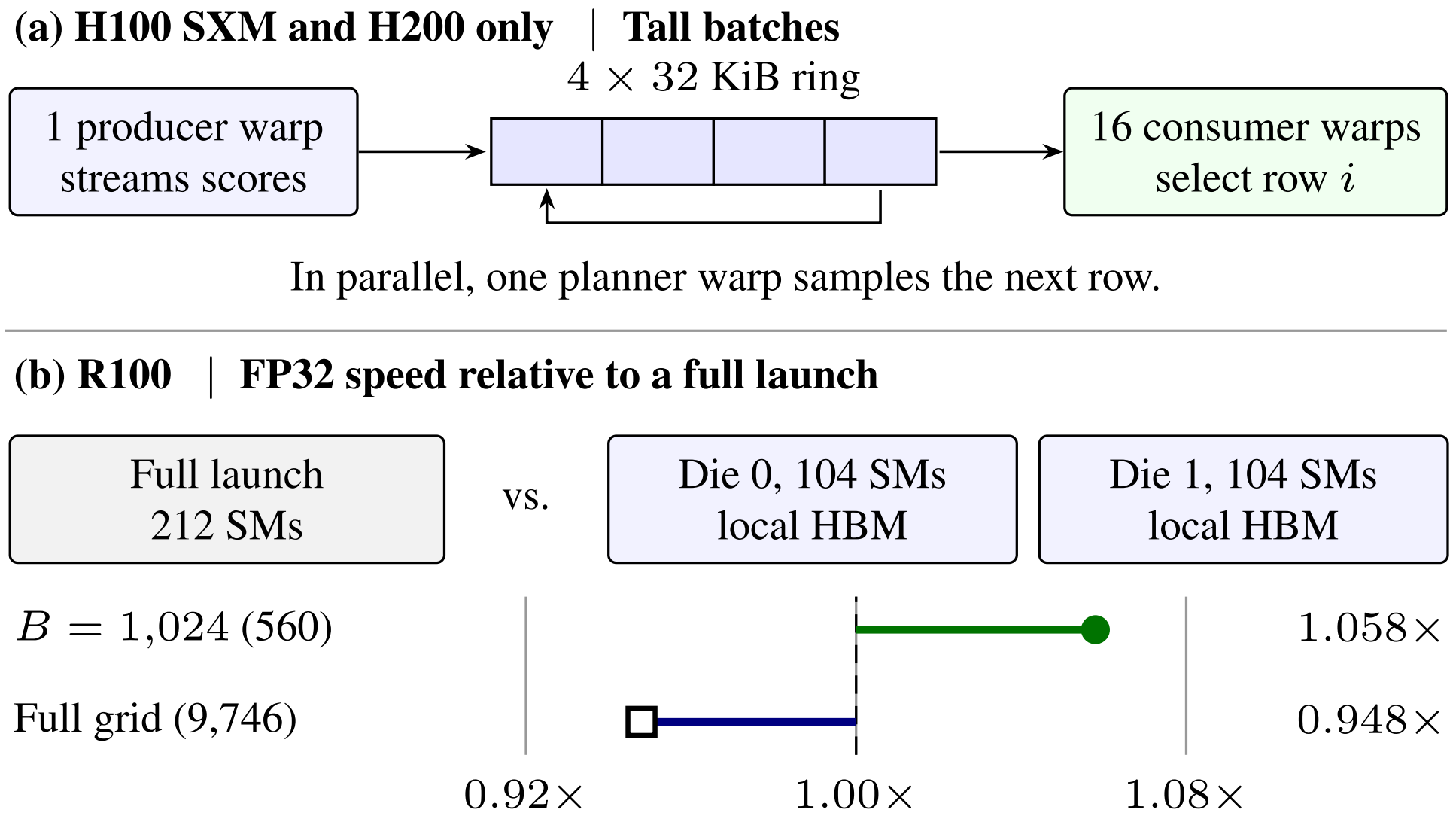

\emph{Hopper dispatch.} H100 SXM and H200 each run the shared kernels on 7,857 FP32 cases and the persistent wrapper on 1,889. Its producer uses \texttt{evict\_first} loads to fill a shared-memory ring as a planner samples ahead (Fig.~\ref{fig:controls}a). H20-3e uses the shared kernels throughout. In Nsight Compute on H100 at $K=2{,}048$, the wrapper reads 1.002 and 1.001 times the valid bytes for BF16 at $B=512$ and FP16 at $B=128$, taking 60.7 and 23.9\us{}. Disabling it raises those ratios to 1.242 and 1.066 and times to 76.7 and 28.7\us{} ($+$26\% and $+$20\%).

\emph{R100 placement.} Kernel spans on all 15 representative shapes follow remote $>$ default $>$ local placement for the same 104\,+\,104 SM split. The full launch falls between remote and default on 11 shapes. Remote/local time averages $1.419\times$ geometrically and peaks at $1.772\times$. On 560 inputs at $B=1{,}024$, local placement gives $1.0592\times$ over the default split (551 wins) and $1.0582\times$ over a full launch (547 wins) by Nsight Systems span. At $N=262{,}127$, throughput rises from 10.20 to 11.23\,TB/s for $K=512$ and 9.95 to 10.86\,TB/s for $K=1{,}024$. CUDA-event graph replay with pre-sharded scores gives $1.0361\times$ over full launch (470 wins). All 90 regressions have $N=16{,}387$ or 16,399. In serial Nsight Compute replays, local placement raises L2 hit rates 3.0--6.7 points over default with mixed effects on long-scoreboard stalls. Remote placement raises these stalls 21.6--24.9 points over local.

\emph{Full-grid control.} In a separate study of all 29,238 R100 cases, inputs already reside in die-local HBM pools with workers pinned to the GPU's local NUMA socket. Per-die execution improves across latency buckets, but 79--88\% of cases finish in under 12\us{}. Dual Green Contexts introduce a launch stagger of about 1\us{} (1.9--2.1\us{} with graph fork/join). Relative to full launch, unconditional splitting yields $0.948\times$, $0.906\times$ and $0.907\times$ by span in FP32, BF16 and FP16 ($0.926\times$, $0.904\times$, $0.897\times$ by CUDA events). Splitting only bandwidth-bound shapes gains 0.7--0.9\% overall by span (0.25--0.42\% by events) and 4.05\% on FP32 L/L cases (1.93\% by events). Working sets of at least 512\,MiB all benefit, by $1.09\times$, $1.18\times$ and $1.13\times$ by span ($1.07\times$, $1.15\times$, $1.11\times$ by events).

\begin{table}[htbp]
\caption{Speed relative to B200 by precision (9,746 cases each) and FP32 region. $G_{275}$ is same-device FP32 speedup over radix on 25 rows at 11 batches with a common radix binary. All entries are geometric means.}\label{tab:portdetail}
\centering\small\setlength{\tabcolsep}{4pt}\renewcommand{\arraystretch}{1.14}
\begin{tabular*}{\columnwidth}{@{\extracolsep{\fill}}l*{8}{r}@{}}
\toprule
GPU & FP32 & BF16 & FP16 & S/S & S/L & L/S & L/L & $G_{275}$\\
\midrule
\measuredPortRows
\bottomrule
\end{tabular*}
\end{table}
\begin{table}[htbp]
\caption{Hardware used for the five-GPU operator study. CC denotes CUDA compute capability. Clocks are device maxima and cap is the configured power limit. Memory is device-visible capacity. Read is the model reference. Copy counts both reads and writes.}\label{tab:device}
\centering\scriptsize\setlength{\tabcolsep}{1.85pt}\renewcommand{\arraystretch}{1.14}
\begin{tabular*}{\textwidth}{@{\extracolsep{\fill}}l*{13}{r}@{}}
\toprule
 & \multicolumn{3}{c}{Compute} & \multicolumn{2}{c}{Clock (MHz)} & \multicolumn{2}{c}{HBM} & L2 & Cap & \multicolumn{4}{c}{Bandwidth (TB/s)}\\
\cmidrule(lr){2-4}\cmidrule(lr){5-6}\cmidrule(lr){7-8}\cmidrule(l){11-14}
GPU & CC & Dies & SMs & SM & Memory & GiB & Bus (bits) & MiB & W & Peak & Read & Copy & Write\\
\midrule
\measuredDeviceRows
\bottomrule
\end{tabular*}
\end{table}

\FloatBarrier
\section{Portability model}\label{app:model}
Section~\ref{sec:porteval} (Eq.~\eqref{eq:model}) defines the Amdahl-style prediction $R_X$ and attainment $\eta_X$ for matched per-case 24-call cold-median speeds $S_X=T_B/T_X$ relative to B200, using minimum traffic $Q=B(sN+4K)$ and transfer weight $w=\min(1,Q/(\mathrm{BW}_B T_B))$. Both residual rules use the same B200 input time and $r_{\mathrm{bw}}=\mathrm{BW}_X/\mathrm{BW}_B$; target selector timings enter only when scoring predictions.

\emph{Calibration.} Table~\ref{tab:device} gives the hardware inputs. All five GPUs expose 228\,KiB of shared memory per SM and up to 227\,KiB per CTA with opt-in. Peak bandwidth is twice the memory clock times the bus width in bytes. We use the reported maximum SM clocks for rate ratios and run at default clock settings. On a 4\,GiB buffer, we tune the block size, unrolling and CTAs per SM for 16-byte vector loads. For single-die Hopper we select the configuration with the fastest single run and use its upper median time over 20 trials after five warm-ups. For B200 and R100 we take the median of 63 cold runs with both dies reading locally. The five read rates reach 88--95\% of peak. Copy and write report the best of 20 runs with default placement. The operator grid uses a single launch with default placement on all devices. On R100 one die reads local HBM at 7.5\,TB/s and remote HBM at 3.9\,TB/s. A separate B200 cold-median read test yields 6.722\,TB/s at default placement, 6.651 split across dies, 7.158 die-local and 4.852 remote.

We compare two residual rates. Clock scaling uses the maximum SM clock ratio $f_X/f_B$. Active-SM scaling multiplies this ratio by the ratio of active SM counts. On the main grid at $B=1$ (173 FP32 inputs, $N\ge131{,}087$), the streaming kernel uses the same $\lceil N/4096\rceil\le64$ CTAs on all five GPUs. Both rates therefore reduce to the clock ratio and median $w$ is 1\%. At $B=1{,}024$ (560 inputs, $N\ge16{,}387$), there is one CTA per row and all SMs have work. Median $w$ is 53\%. R100 has a read bandwidth ratio of 2.354, a clock ratio of 1.234 and an SM-count-times-clock ratio of 1.767. Its measured speed divided by the respective large-batch predictions is 83.5\% under active-SM scaling and 103.3\% under clock scaling. For the active-SM model, substituting unlocalized read, copy or theoretical bandwidth gives attainments of 0.93, 0.88 and 0.82, respectively.

\begin{table}[htbp]
\caption{FP32 streaming speed relative to B200. $S$ and $R$ are geometric means of measured and predicted speed. Mean and P90 summarize $100|R_X/S_X-1|$ per input. SM and Clk denote active-SM and clock scaling. Lower blocks vary read references (B200/R100 in TB/s) for the archived R100 timings and the paired retest ($F$ uses 212 SMs, $L$ uses a 208-SM split).}\label{tab:model}
\centering\footnotesize\setlength{\tabcolsep}{3.0pt}\renewcommand{\arraystretch}{1.14}
\begin{tabular*}{\linewidth}{@{\extracolsep{\fill}}lrrrrrrr@{}}
\toprule
 & & \multicolumn{2}{c}{Predicted $R$} & \multicolumn{2}{c}{Mean (\%)} & \multicolumn{2}{c}{P90 (\%)}\\
\cmidrule(lr){3-4}\cmidrule(lr){5-6}\cmidrule(l){7-8}
GPU & $S$ & SM & Clk & SM & Clk & SM & Clk\\
\midrule
\multicolumn{8}{@{}l}{$B=1$, 173 inputs (both models coincide)}\\
\measuredModelOne
\midrule
\multicolumn{8}{@{}l}{$B=1{,}024$, 560 inputs (read rates in Table~\ref{tab:device})}\\
\measuredModelLarge
\midrule
\multicolumn{8}{@{}l}{$B=1{,}024$, archived R100 under default-placement refs.}\\
cold (6.732/13.655) & 1.695 & 1.902 & 1.577 & 14.57 & 7.34 & 27.85 & 11.19\\
bulk (7.182/14.038) & 1.695 & 1.859 & 1.527 & 12.55 & 9.79 & 25.92 & 14.86\\
best (7.362/13.959) & 1.695 & 1.830 & 1.499 & 11.65 & 11.29 & 24.57 & 16.83\\
\midrule
\multicolumn{8}{@{}l}{$B=1{,}024$, paired R100 localization retest ($F$: 212, $L$: 208\,SM)}\\
$F$, loc.\ (7.174/16.887) & 1.698 & 2.030 & 1.642 & 20.97 & 4.85 & 33.24 & 7.57\\
$F$, cold (6.732/13.655) & 1.698 & 1.902 & 1.577 & 14.40 & 7.38 & 27.68 & 11.35\\
$F$, best (7.362/13.959) & 1.698 & 1.830 & 1.499 & 11.50 & 11.42 & 24.17 & 16.92\\
$F$, fix $w$ (7.174/13.959) & 1.698 & 1.855 & 1.524 & 12.26 & 10.05 & 25.41 & 15.18\\
$L$, arch.\ (7.174/16.887) & 1.796 & 2.009 & 1.642 & 14.34 & 8.61 & 28.41 & 13.33\\
$L$, job (7.362/16.731) & 1.796 & 1.970 & 1.607 & 12.62 & 10.33 & 26.87 & 15.73\\
\bottomrule
\end{tabular*}
\end{table}

Across the other 2,942 inputs that stream on all five GPUs ($B=2$ through 512), clock MAPE is 9.93\% on H100 SXM, 10.73\% on H200, 11.19\% on H20-3e and 6.06\% on R100. At $B=1{,}024$, the clock model predicts $1.281\times$ for H200 over H100 SXM, versus $1.297\times$ measured. These two devices match in SM count and clock. H200 and H20-3e match in clock and peak bandwidth but differ in SM count and power limit. On the 133 shared-family inputs (four shapes), giving each shape equal weight yields clock MAPE of 2.12\%, 2.16\% and 22.90\% on H100 SXM, H200 and H20-3e, respectively.

\emph{Holding inputs fixed.} The 133 main and 427 tall-batch inputs on the 132-SM GPUs differ in shape. On H20-3e all 560 inputs take the main path. For the same 427 inputs we alternated this path with a forced tall-batch launch on identical buffers using the actual 78-SM geometry. Each of three cards ran 24 cold calls per path per input, with a different input order on each card. Taking the median speed ratio across cards per input and then the geometric mean gives $0.945\times$ for the forced path, with 102 wins. The production measurements in Tables~\ref{tab:hw} and~\ref{tab:model} use the unmodified planner.

\emph{Bandwidth sensitivity.} On archived R100 timings, changing both read references from die-local to default placement reduces active-SM MAPE and raises clock MAPE (Table~\ref{tab:model}). On the paired retest, holding the B200 reference and per-input weights fixed, switching from full launch to the 208-SM split raises clock MAPE from 4.85\% to 8.61\%. Keeping the full launch and changing only R100's reference from 16.887 to 13.959\,TB/s raises it to 10.05\%. Active-SM MAPE falls from 20.97\% to 14.34\% and 12.26\%, respectively. These shifts are consistent with offsetting errors. Total kernel times cannot uniquely identify the two components.

\emph{Matching full waves.} We fixed the 256-thread plan on 294 inputs (seven shapes) at four resident CTAs per SM. One wave contains 592 rows on B200, 312 on H20-3e and 848 on R100. We compare per-row throughput at one, two and three waves per device using 12 cold calls per point. On H20-3e, active-SM MAPE is 12.59\% at fixed $B=1{,}024$ and falls to 3.25\%, 2.73\% and 1.76\% at equal wave counts. The measured-to-predicted ratios are 102.86\%, 102.33\% and 101.56\%. R100 reaches 97.87\%, 96.66\% and 94.60\% under the same plan, versus 86.76\%, 85.33\% and 83.56\% under its production planner. On the 30 longest V4 Pro rows, the fixed plan gives R100 ratios of 104.60\%, 93.68\% and 90.85\%. Equal wave counts change the batch size, so these ratios describe throughput at different workloads. In a separate 18-call R100 sweep, correcting for wave fill reduced active-SM MAPE from 11.87\% to 7.19\% at $B=1{,}024$ under the best default read rates but increased errors at 715, 1,467 and 2,101 rows under all three bandwidth references.

\emph{Paired selector profiles.} On B200 and R100 we compare the selector with a read-only scan using the same FP32 scores, one CTA per row and the same thread count. On the shortest row ($N=16{,}387$), both GPUs use 256 threads per CTA and their selector warp instruction counts agree within 0.3\%. At $B=1{,}024$, the selector executes $2.12$--$3.35\times$ as many warp instructions as the scan on B200 and $2.84$--$5.12\times$ on R100, with $0.08$--$9.88\%$ and $2.0$--$5.4\%$ more DRAM bytes read, respectively. On the longest row ($N=262{,}127$, $K=512$, three pairs per GPU), CTA-barrier waits occupy 6.37\% of active warp cycles in the B200 selector and 12.20\% in the R100 selector (matched scans, 1.28\% and 4.85\%). Cold CUDA event timings give an R100 speedup of $1.94\times$ for the selector and $1.60\times$ for its matched scan. On the longest row, switching R100 to the full B200 plan increases its cold time from 105.92 to 124.50\us{}.

\FloatBarrier
\clearpage
\section{End-to-end details}\label{app:agentx}
\emph{Model accuracy.} With \gvr{} in decode and prefill on eight B200 GPUs, 5-shot GSM8K accuracy (mean of strict and flexible match) is 95.72\%, 95.41\% and 95.19\% for V3.2, V4 Flash and V4 Pro, against 95.45\%, 95.49\% and 94.92\% with radix; the standard error is about 0.6 points.

\emph{AgentX.} Table~\ref{tab:agentx} reads the GB300 frontiers of Fig.~\ref{fig:agentx}b at six output rates per GPU. ``Gen.'' and ``Ctx.'' attribute the gain to the generation and context stages by swapping one stage's measurement at a time and averaging the two orders. The gain is smallest where the frontier is set by low-concurrency configurations and rises to 26.6\% at the highest output rates per GPU, which is consistent with selection taking a larger share of each step in larger generation batches. Omitting any one generation pair keeps the 1,000\,tokens/s/GPU gain within 9.1--11.6\%; anchoring context on any of the 21 valid context pairs gives 9.7--16.1\%. At 100\,tokens/s per user, projected output per GPU rises from 1,192 to 1,368\,tokens/s ($+$14.8\%). The deployment used disaggregated context and generation workers, speculative decoding with 3, 5, 6 or 7 draft tokens, attention data parallelism and FP8 KV cache; context requests averaged about 155K input tokens with about 96\% KV reuse, and requests produced 1,030 output tokens on average.

\emph{AgentX configuration.} All stages served DeepSeek-V4 Pro with NVFP4 weights on GB300 GPUs, measured once with the TensorRT-LLM radix selector and once with \gvr{} at otherwise identical settings. The 81 valid paired generation configurations use attention tensor parallelism with expert parallelism on 4 or 8 GPUs (TEP4: 12, TEP8: 15) or attention data parallelism with expert parallelism on 8, 16 or 32 GPUs (DEP8: 3, DEP16: 27, DEP32: 24), with 3, 5, 6 or 7 MTP draft tokens and 1 to 3,072 concurrent requests; requests produce 1,030 output tokens on average. The 21 valid context configurations use DEP4, DEP6 or DEP8 workers with up to 64 or 256 requests and 4,096 or 8,192 tokens per batch, at 32 to 512 concurrent requests and 94.8--96.9\% KV-cache reuse. One generation configuration, one context configuration and three unpaired runs were excluded due to transient cluster and scheduler instability during the sweep. Eq.~\eqref{eq:frontier} combines the per-GPU rates of the two stages under continuous allocation to give the frontier of Fig.~\ref{fig:agentx}b.

\begin{table}[htbp]
\caption{AgentX on GB300: per-user output rate at fixed output rate per GPU, and the share of the gain from each stage (percentage points).}\label{tab:agentx}
\centering\small\setlength{\tabcolsep}{4pt}\renewcommand{\arraystretch}{1.14}
\begin{tabular*}{\linewidth}{@{\extracolsep{\fill}}rrrrrr@{}}
\toprule
Tokens/s/GPU & Radix & Self-sampl. & Gain & Gen. & Ctx.\\
\midrule
100 & 198.4 & 208.6 & 5.1\% & 5.1 & 0.0\\
250 & 164.7 & 168.5 & 2.4\% & 2.3 & 0.0\\
500 & 153.0 & 160.2 & 4.7\% & 4.6 & 0.0\\
750 & 143.2 & 152.8 & 6.7\% & 6.6 & 0.1\\
1,000 & 120.9 & 133.7 & 10.6\% & 9.8 & 0.7\\
1,400 & 75.7 & 95.9 & 26.6\% & 23.5 & 3.1\\
\bottomrule
\end{tabular*}
\end{table}

\clearpage
\section{16-bit scores and deterministic selection}\label{app:modes}
\emph{BF16 and FP16.} Table~\ref{tab:modes} summarizes the 16-bit and deterministic measurements. The four families accept 16-bit order-preserving keys. Equal-key crossing bins can be emitted by count, and otherwise two 8-bit digit histograms locate the boundary key. Casting may change membership through boundary ties. On the same B200 source and 24-cold-call grid, BF16 is 1.47$\times$ and FP16 1.51$\times$ faster than FP32. In a separate same-buffer BF16 comparison, DeepSelect time divided by \gvr{} time has a geometric mean of 2.34$\times$ and a minimum of 0.91$\times$. \Gvr{} wins 9,739 of 9,746 cases (99.93\%). Input conversion occurs outside timing.

\emph{Deterministic mode.} An optional FP32 mode makes the output a fixed function of the input for a given route. It breaks boundary ties toward the smallest index and fixes the output order: register families emit in slot order, streaming CTAs stage candidates in per-warp segments in program order, and the merging CTA of a split row canonicalizes the candidate list with a bitmap or bitonic sort. The framework widens 16-bit inputs to FP32 before calling this mode. Its geometric-mean overhead on B200 is 10.7\%, 16.1\% and 16.9\% for V4 Flash, V4 Pro and V3.2. Because ties go to the smallest indices, the selected set is the same on every route; the output order is fixed per route, so the index arrays need not be bitwise identical across GPUs or across routes chosen for different batch sizes.

\begin{table}[htbp]
\caption{16-bit scores and deterministic selection on B200 (9,746 cases each).}\label{tab:modes}
\centering\small\setlength{\tabcolsep}{4pt}\renewcommand{\arraystretch}{1.14}
\begin{tabular*}{\linewidth}{@{\extracolsep{\fill}}lr@{}}
\toprule
Measurement & Value\\
\midrule
\measuredModeRows
\bottomrule
\end{tabular*}
\end{table}

\FloatBarrier
\section{Reproducibility}\label{app:repro}
The artifact records fingerprints and padded strides for 886 rows, matched timings across five GPUs, per-input routes and the hardware inputs in Table~\ref{tab:device}. The TensorRT-LLM build ran with Python 3.12.3, PyTorch 2.14.0a0 (26.09), CUDA 13.4, CuTe DSL 4.8.0, TVM FFI 0.1.13.post2 and Nsight Systems 2026.5.1; HPC-Ops Top-K (\texttt{9d3e7ca}) was built in the same container for \texttt{sm\_100a} with its official CMake flags. B200 selector comparisons use means of ten cold calls. Portability uses medians of 24 cold calls, followed by a geometric mean over cases. Both use ten warm-ups and a 512\,MiB eviction before each cold call. We verify each output against same-precision \texttt{torch.topk}. Figure~\ref{fig:dispatch} uses 264 host-planner decisions from the measured source. The paired decode and AgentX stage measurements retain their original provenance.

\end{document}